\documentclass[11pt]{article}
\usepackage[left=1in,top=1in,right=1in,bottom=1in]{geometry}
\usepackage{times,url}
\usepackage[small]{caption}
\usepackage{graphicx,amsmath,amsthm,amssymb,booktabs}
\usepackage{algorithm}
\usepackage[noend]{algpseudocode}
\usepackage{microtype}
\usepackage[switch]{lineno}
\usepackage{verbatim}
\newtheorem{theorem}{Theorem}
\newtheorem{definition}{Definition}
\newtheorem{lemma}{Lemma}
\newtheorem{proposition}{Proposition}
\newtheorem{corollary}{Corollary}

\newcommand{\UQ}{U^{\mathrm Q}}

\newcommand{\Up}{\mathcal U}

\allowdisplaybreaks

\begin{document}

\author{
Sam Ganzfried\\
Ganzfried Research and Cornell University\\
\texttt{sam.ganzfried@gmail.com}
}

\date{\vspace{-5ex}}

\title{Certified Best-Response Search in Multiplayer Imperfect-Information Stochastic Games}

\maketitle

\begin{abstract}
We present an algorithm for computing a best response in multiplayer imperfect-information stochastic games with persistent private types and an acyclic public state graph. The algorithm maintains a joint distribution over opponents' types and returns a contingent plan with a bound on its payoff loss relative to an optimal response. We use the algorithm to evaluate strategy profiles in a four-player naval security game. On a benchmark, our algorithm reduces running time
by a factor of approximately 100 compared with our reimplementation of an earlier parallel algorithm
using a likelihood cutoff of $10^{-4}$. We also tighten the standard upper bound obtained by
assuming that all opponents' types are revealed after
the first action. We prove that if each type profile
induces a unique optimal action at every subsequent
decision, pairwise comparisons suffice to detect
any strict overestimate by the original bound.
\end{abstract}

\section{Introduction}
Computing a best response is a fundamental task in games. Typically it can be performed efficiently, while computing a Nash equilibrium is PPAD-hard even for
two-player general-sum normal-form games~\cite{Chen06:Settling}. Since strategies are fixed for the opposing players, computing a best response is just a single-agent optimization problem, and is often significantly easier than computing solution concepts that involve reasoning about multiple players' strategies. Computing a best response is important for three main reasons. First, if we are able to formulate a prediction for the strategies of the opposing players, then computing a best response would allow us to obtain the highest possible expected payoff against this predicted model. Second, several algorithms for computing Nash equilibrium, such as fictitious play~\cite{Brown51:Iterative}, require the computation of best responses as a subroutine. And third, when an approximate Nash equilibrium $\sigma^*$ has been computed, computing a best response for each player allows us to quantify the degree of approximation error:
$$\epsilon(\sigma^*) = \max_{i \in N} \max_{s_i \in S_i} \left[ u_i(s_i,\sigma^*_{-i}) - u_i(\sigma^*) \right].$$
Here $N$ denotes the set of players, $S_i$ denotes the set of pure strategies for player $i \in N$, $u_i$ denotes the utility function for player $i$, $\sigma^*_i$ is the component of $\sigma^*$ corresponding to player $i$'s strategy, and $\sigma^*_{-i}$ denotes the components of $\sigma^*$ corresponding to the strategies of the players excluding player $i.$

In a normal-form game with any number of players, a best
response can be computed in polynomial time. The same is
true for extensive-form games with perfect recall, with
either perfect or imperfect information, where the running
time is polynomial in the size of the game tree. Extensive form can be 
used to model sequential actions of a known duration; 
however, the tree can be exponentially large in the number of stages. Such games can be
modeled compactly as \emph{stochastic games}.
If the game state is fully observable and the other
players follow fixed Markov strategies, computing a best
response for player $i$ reduces to solving a Markov
decision process (MDP), which can be done in polynomial
time for a polynomially bounded finite horizon. However,
when players have private information, computing a best
response can require solving a partially observable
Markov decision process (POMDP). The decision problem
of whether a policy attaining an expected payoff of at least a specified threshold
exists in a finite-horizon POMDP is PSPACE-complete,
even when the horizon is bounded by the number of
states~\cite{Papadimitriou87:Complexity}. 

\begin{definition}
\label{def:iisgppt}
An \emph{imperfect-information stochastic game with persistent
private types} is a tuple\\ $(Q,q_0,N,T,\lambda,A,O,P,r)$, where:
\begin{itemize}
\item $Q$ is a finite set of publicly observable game states,
\item $q_0 \in Q$ is the initial game state,
\item $N$ is a finite set of $n$ players,
\item $T = \prod_{i \in N} T_i$, where $T_i$ is player $i$'s
finite set of possible private types,
\item $\lambda \in \Delta(T)$ is the prior distribution over type profiles,
\item $A = \prod_{i \in N} A_i$, where $A_i$ is player $i$'s
finite action set and $A_i(q,t_i) \subseteq A_i$ is the
nonempty set of actions available to player $i$ at state $q$
given type $t_i$,
\item $O = \prod_{i \in N} O_i$, where $O_i$ is player $i$'s
finite set of possible observations,
\item $P : Q \times T \times A \rightarrow
\Delta((Q \cup \{\bot\}) \times O)$ is the transition
probability function, where $P(\hat{q},o \mid q,t,a)$
is the probability of transitioning from state $q$ to state
$\hat{q}$ and generating observation profile $o$ given type
profile $t$ and action profile $a$, with $\bot$ denoting
termination, and
\item $r = (r_1,\ldots,r_n)$, where
$r_i : Q \times T \times A \rightarrow \mathbb{R}$ is the
expected stage payoff function for player $i$.
\end{itemize}
\end{definition}

In this paper we study imperfect-information stochastic games
with persistent private types. The type profile
is drawn according to $\lambda$ and remains fixed
throughout the game. Note that $\lambda$ is a general joint
distribution, and we do not assume independence. 
Without loss of generality, we assume that each player's marginal
private type distribution has full support.
Players choose their own actions simultaneously 
in the \emph{stage game} associated with each game state $q \in Q$.
Each player observes their own private type,
the public state, their own actions, and their observations
$o_i \in O_i$, which may include actions taken by other
players and realized payoffs. Players have perfect recall
and maximize expected cumulative undiscounted payoffs.
We also assume that the directed graph of nonterminal
state transitions is acyclic.

We are interested in computing best responses against fixed
opponent strategies that depend only on the current public
state and each opponent's own private type. This problem is
a special case of computing an optimal policy in a POMDP.
A challenge is that two histories ending at the same public
state may induce different beliefs about the opponents'
private types and warrant different responses.
Even with few public states, a tree of actions and observations can grow exponentially in the horizon.
Earlier work recursively evaluated actions over progressively longer
horizons, updating beliefs about each opponent's private
type using Bayes' rule for each possible successor
state~\cite{Ganzfried21:Computing}.
A subsequent approach parallelized this procedure by
assigning the subtree corresponding to each initial action
to a separate processor core~\cite{Ganzfried22:Best}.
However, each subtree could still grow exponentially in
the horizon, and neither approach provided a bound on
the approximation error introduced by limiting the search
depth or ignoring transitions with sufficiently low
probability.

We present \emph{Certified Best-Response Search}
(Certified BR), an algorithm that, for a given player
and private type, maintains an interval for the
best-response value and a contingent plan that
attains the lower endpoint.
A backward pass supplies candidate plans and an upper bound at every public state.
During search, we use Bayes' rule to update the joint
distribution over opponents' private types after each
observation. Maintaining the joint distribution allows
us to capture correlations between opponents' types
that can arise even when their prior distributions
are independent.
We weight each branch by its probability of being reached
and prune an action whenever its upper bound is no
greater than the payoff of the best feasible plan
found so far.
The algorithm can be terminated at any time, with the interval width
providing an upper bound on the difference
between the expected payoffs of the current plan and optimal response.

We also investigate the tightness of an upper bound obtained
by assuming that the opponents' private types are revealed
after the first action. We prove that if each type profile
induces a unique optimal action at every subsequent decision
when the types are known, then pairwise comparisons suffice
to detect any strict overestimate. We provide a tight bound
on the number of type profiles that must be considered
when optimal actions can tie, and derive a tighter upper
bound by requiring a common action across all possible
type profiles.

Our setting has a special structure that we can exploit.
The corresponding POMDP exhibits mixed
observability~\cite{Ong09:POMDPs}, since the public state is fully
observable while the opponents' private types are hidden
and remain fixed throughout the game. At each public state,
the expected payoff of a fixed contingent plan is linear in
the belief over the opponents' type profiles, and the optimal
value is the upper envelope of these linear
functions~\cite{Smallwood73:Optimal}.
For best-response computation, we only need to compute an
optimal policy for a given initial belief. Several existing
POMDP algorithms exploit this property. Point-based value
iteration performs backups at selected
beliefs~\cite{Pineau03:Point}, and SARSOP focuses on beliefs
reachable under optimal policies~\cite{Kurniawati08:SARSOP}.
Heuristic search value iteration uses upper and lower bounds
to guide exploration from an initial
belief~\cite{Smith04:Heuristic}. Our algorithm similarly
uses upper and lower bounds to guide the search, together
with branch-and-bound pruning~\cite{Ross08:Online}.
It maintains a complete contingent plan, including
continuations at which the search was terminated early.
We exploit the persistence of private types to precompute,
for each public state and each pair of opposing type profiles,
a lower bound on the aggregate payoff loss incurred by
following a common contingent plan instead of an optimal
plan for each type profile separately. These bounds can be
reused across different histories that reach the same public
state, even if they induce very different beliefs about the
opponents' private types.

\section{Certified Best-Response Search}
\label{sec:search}
Fix a player $p \in N$, a private type $t_p \in T_p$, and a strategy profile
$\sigma_{-p}$ for the opposing players. Let $v(\pi)$
denote the expected payoff to player $p$ conditional on
having type $t_p$ and following a contingent plan $\pi$,
which specifies an action at each of the player's
information sets. Given $\eta \geq 0$, our objective is
to compute a plan $\pi$ and bounds $L$ and $U$ satisfying
\begin{equation}
 L=v(\pi)\le V^*:=\max_{\pi'}v(\pi')\le U,
 \quad U-L\le\eta .
 \label{eq:target}
\end{equation}
Since player $p$ observes their private type before acting,
the plans computed separately for each type collectively
constitute a strategy for player $p$. If the algorithm
terminates before achieving the desired accuracy, $U-L$
still provides an upper bound on the suboptimality of $\pi$.

Let $t_{-p}^1,\ldots,t_{-p}^m$ denote the type profiles
of the opposing players that have positive probability
conditional on player $p$ having type $t_p$. 
Let $b=(b_1,\ldots,b_m)$ denote player
$p$'s initial belief over profiles, where
$
b_i = \frac{\lambda(t_p,t_{-p}^i)}
{\sum_{j=1}^m \lambda(t_p,t_{-p}^j)}.
$
For convenience, we refer to each opposing type profile
as a \emph{type}.

Let $A_q = A_p(q,t_p)$ denote the set of actions available
to player $p$ at public state $q$, which is independent of
the opponents' types. Since each opponent's strategy depends only on the public
state and their own private type, the expected immediate
payoff and the joint distribution of the subsequent public
state and observation for player $p$, conditional on the
current public state $q$, opposing type $i$, and action
$a \in A_q$, are independent of the history of play.

Let $\mu_i(a_{-p} \mid q)$ denote the probability that
the opponents play action profile $a_{-p}$ at public state
$q$ given opposing type $i$,
\[
\mu_i(a_{-p} \mid q) =
\prod_{j \neq p} \sigma_j(a_j \mid q,t_j^i).
\]
Let $t^i=(t_p,t_{-p}^i)$ and let $y=(\hat q,o_p)$ denote
the signal received by player $p$ following an action,
consisting of the subsequent public state and player $p$'s
observation. Averaging over the opponents' actions gives
\begin{equation}
\begin{aligned}
\bar r_i(q,a) &=
\sum_{a_{-p}} \mu_i(a_{-p}\mid q)
r_p(q,t^i,(a,a_{-p})), \\
p_i(y\mid q,a) &=
\sum_{a_{-p}} \mu_i(a_{-p}\mid q) \\
&\quad \cdot \sum_{o_{-p}}
P(\hat q,(o_p,o_{-p})\mid q,t^i,(a,a_{-p})).
\end{aligned}
\label{eq:averaging}
\end{equation}
We restrict $y$ to nonterminal transitions, so that
$1-\sum_y p_i(y\mid q,a)$ is the probability of
termination. We denote the public state associated
with signal $y$ by $q_y$.

Our algorithm first averages over the opponents' actions
using Equation~\eqref{eq:averaging}. It then performs a
backward pass through the public states in reverse
topological order to construct lower and upper bounds on
the best-response value that can be evaluated at any
belief. Finally, it performs a forward search from
$(q_0,b)$ until the difference between the upper and lower
bounds is at most $\eta$ or the computational budget is
exhausted. 

We maintain a vector of unnormalized belief weights
$w=(w_1,\ldots,w_m)$, initialized to $w=b$.
After taking action $a$ at public state $q$ and
receiving signal $y$, we update the weights:
\begin{equation}
w_i^{a,y} = w_i p_i(y \mid q,a).
\label{eq:update}
\end{equation}
The sum of the updated weights is the probability of
reaching the corresponding history under the sequence
of actions taken by player $p$. Normalizing these weights
gives the posterior distribution over types whenever
this probability is positive. Using unnormalized weights
allows us to incorporate the probability of reaching each
history directly into the value function.
For a feasible contingent plan $\pi$, let $v_i^\pi(q)$
denote the expected cumulative payoff to player $p$
starting from public state $q$ conditional on opposing
type $i$. Let $v^\pi(q)=(v_1^\pi(q),\ldots,v_m^\pi(q))$
and $\bar r(q,a)=(\bar r_1(q,a),\ldots,\bar r_m(q,a))$.
By backward induction, we obtain the following Bellman
equations:
\begin{equation}
\begin{aligned}
V(q,w) &= \max_\pi w \cdot v^\pi(q)
= \max_{a \in A_q} V_a(q,w), \\
V_a(q,w) &= w \cdot \bar r(q,a)
+ \sum_y V(q_y,w^{a,y}).
\end{aligned}
 \label{eq:bellman}
\end{equation}
Here $V_a(q,w)$ denotes the optimal weighted payoff
when player $p$ is required to take action $a$ at $q$.
We have $V(q,0)=0$ and $V^*=V(q_0,b)$.
To see why Equation~\eqref{eq:bellman} holds, consider
a plan $\pi$ that initially takes action $a$ and follows
a continuation plan $\pi_y$ after receiving signal $y$.
Its weighted payoff is
\[
w \cdot v^\pi(q) = w \cdot \bar r(q,a)
+ \sum_y w^{a,y} \cdot v^{\pi_y}(q_y).
\]
Since the continuation plans can be optimized independently
for each signal, maximizing over these plans and the initial
action gives Equation~\eqref{eq:bellman}. Randomization
cannot improve the payoff. Furthermore, $V(q,w)$ is convex
and positively homogeneous in $w$, since it is the maximum
of finitely many linear functions of $w$.

\subsection{Upper and lower bounds on best-response value}

We use two standard POMDP bounds~\cite{Ross08:Online,Hauskrecht00:Value} to bound $V(q,w)$ at nodes that have
not yet been expanded. The upper bound assumes
opponents' types are revealed after the next action.
The lower bound is obtained by evaluating a collection
of feasible contingent plans. 

Suppose that player $p$ knows the opposing type $i$.
Let $F_i(q)$ denote the optimal expected payoff starting
from public state $q$ under this assumption, and let
$Q_i(q,a)$ denote the corresponding expected payoff when
player $p$ initially takes action $a$ and subsequently
plays optimally. These quantities can be computed in
reverse topological order as follows:
\begin{equation}
\begin{aligned}
Q_i(q,a) &= \bar r_i(q,a) +
\sum_y p_i(y \mid q,a) F_i(q_y), \\
F_i(q) &= \max_{a \in A_q} Q_i(q,a).
\end{aligned}
\label{eq:full}
\end{equation}
We define the opportunity cost of taking action $a$
at state $q$ given type $i$ as
\[
g_i(q,a) = F_i(q) - Q_i(q,a) \geq 0.
\]
If the opposing type is revealed immediately, the optimal
weighted payoff is
\[
H(q,w) = \sum_{i=1}^m w_i F_i(q).
\]
We obtain a tighter upper bound by assuming that the
opposing type is revealed only after player $p$ takes
their first action. This is known as the QMDP upper
bound~\cite{Littman95:Learning,Ross08:Online}.
\begin{equation}
\begin{aligned}
U_a(q,w) &= \sum_{i=1}^m w_i Q_i(q,a), \\
U^Q(q,w) &= \max_{a \in A_q} U_a(q,w).
\end{aligned}
\label{eq:qmdp}
\end{equation}
Since additional information cannot decrease the optimal
expected payoff, $V_a(q,w) \leq U_a(q,w)$ for
all $a \in A_q$ and
\[
V(q,w) \leq U^Q(q,w) \leq H(q,w).
\]

To compute a lower bound, we construct a collection
$\Pi_q$ of feasible contingent plans for each public
state $q$ in reverse topological order. Consider a belief
$z \in \Delta(\{1,\ldots,m\})$ and an action $a \in A_q$.
For each possible signal $y$, we select a continuation
plan
\[
\pi_y \in \arg\max_{\pi \in \Pi_{q_y}}
z^{a,y} \cdot v^\pi(q_y),
\]
where $z^{a,y}$ is computed using Equation~\eqref{eq:update}.
The resulting contingent plan has payoff vector
$\alpha^a$ given by
\begin{equation}
\alpha_i^a = \bar r_i(q,a) +
\sum_y p_i(y \mid q,a)v_i^{\pi_y}(q_y).
\label{eq:plan}
\end{equation}
We select an action $a^* \in \arg\max_{a \in A_q}
z \cdot \alpha^a$ and add the corresponding plan to
$\Pi_q$ if $\Pi_q$ is empty or
\[
z \cdot \alpha^{a^*} >
\max_{\pi \in \Pi_q} z \cdot v^\pi(q).
\]
We repeat this procedure for a collection of beliefs $z$.
Since each resulting plan specifies a continuation for
every possible signal, it is feasible regardless of the
belief used to construct it. Thus, for any nonnegative
weight vector $w$, we obtain the lower bound
\[
L(q,w) = \max_{\pi \in \Pi_q} w \cdot v^\pi(q)
\leq V(q,w).
\]

\subsection{Search algorithm and correctness}
\label{sec:search-alg}
Algorithm~\ref{alg:search} performs a forward search
starting from $(q_0,b)$ to refine the bounds computed
in the backward pass. Let $\bar U_a(q,w)$ denote an
upper bound on $V_a(q,w)$. We can use the QMDP upper
bound $U_a(q,w)$ from Equation~\eqref{eq:qmdp} or a tighter bound 
from Section~\ref{sec:theory}.
At each node $(q,w)$, we initialize
\[
L = L(q,w), \qquad
U = \max_{a \in A_q} \bar U_a(q,w).
\]
If $U-L \leq \eta$ or the expansion budget has been
exhausted, we return these bounds together with a plan
attaining $L$. Otherwise, we expand the node, considering
only actions $a$ for which $\bar U_a(q,w)>L$.
For each such action $a$ and possible signal $y$, let
$[L_{a,y},U_{a,y}]$ denote the current bounds on
$V(q_y,w^{a,y})$. We compute updated bounds on $V_a(q,w)$:
\begin{equation}
\label{eq:action-bounds}
\begin{aligned}
\ell_a &= w \cdot \bar r(q,a) + \sum_y L_{a,y}, \\
u_a &= \min\left\{\bar U_a(q,w),
w \cdot \bar r(q,a) + \sum_y U_{a,y}\right\}.
\end{aligned}
\end{equation}
The plan attaining $\ell_a$ takes action $a$ and follows
the plan attaining $L_{a,y}$ upon receiving signal $y$.
Whenever $\ell_a > L$, we store this plan and update
$L=\ell_a$.
If $u_a \leq L$, action $a$ can be pruned since it
cannot improve upon the best plan found so far. If
$L < u_a \leq L+\eta$, further exploration of action
$a$ is unnecessary, since it can improve the current
plan's weighted payoff by at most $\eta$. However, we retain
its upper bound when computing the final upper bound
for the node.

\begin{algorithm}[t]
\caption{$\textsc{Certified BR Search}(q,w,\eta)$}
\label{alg:search}
\begin{algorithmic}[1]
\Require Tolerance $\eta$, shared expansion budget,
precomputed plan collections and upper bounds
\State $\pi \in \arg\max_{\pi' \in \Pi_q}
w \cdot v^{\pi'}(q)$
\State $L \gets w \cdot v^\pi(q)$
\State $U \gets \max_{a \in A_q} \bar U_a(q,w)$
\If{$U-L\le\eta$ or the budget is exhausted}
    \State \Return $(L,U,\pi)$
\EndIf
\State Decrement the expansion budget by one.
\State $B \gets \varnothing$
\For{each $a \in A_q$ with $\bar U_a(q,w)>L$}
    \State $B \gets B \cup \{a\}$
    \For{each possible signal $y$}
        \State Initialize $(L_{a,y},U_{a,y},\pi_{a,y})$
				at $(q_y,w^{a,y})$ using lines 1--3.
    \EndFor
    \State Compute $(\ell_a,u_a)$ using
    Equation~\eqref{eq:action-bounds}.
    \If{$\ell_a>L$}
        \State $L\gets\ell_a$
        \State $\pi\gets(a,(\pi_{a,y})_y)$
    \EndIf
\EndFor
\For{$a \in B$ in decreasing order of $u_a$}
		\State Allocate tolerances $\eta_{a,y}$ to children
			with $U_{a,y}>L_{a,y}$.
		\For{such $y$ in decreasing order of $U_{a,y}-L_{a,y}$}
        \If{$u_a \leq L+\eta$ or the budget is exhausted}
            \State \textbf{break}
        \EndIf
        \If{$U_{a,y}-L_{a,y}>\eta_{a,y}$}
            \State $(L_{a,y},U_{a,y},\pi_{a,y}) \gets
            \textsc{Certified BR Search}(q_y,w^{a,y},\eta_{a,y})$
            \State Recompute $(\ell_a,u_a)$ using
            Equation~\eqref{eq:action-bounds}.
            \If{$\ell_a>L$}
                \State $L\gets\ell_a$
                \State $\pi\gets(a,(\pi_{a,y})_y)$
            \EndIf
        \EndIf
    \EndFor
\EndFor
\State \Return $(L,\max(\{L\}\cup\{u_a:a\in B\}),\pi)$
\end{algorithmic}
\end{algorithm}

For each action $a$, we allocate nonnegative error
tolerances $\eta_{a,y}$ to the successor nodes such that
\[
\sum_y \eta_{a,y} \leq \eta.
\]
Each action can be allocated the full error tolerance
$\eta$, since the Bellman equation takes a maximum over
actions and a sum over signals. Furthermore, since the
weights are unnormalized, the probability of reaching
each successor node is already incorporated into its
interval width. In our implementation, we allocate 98\% of the error
tolerance for each action among its successor nodes
in proportion to the square roots of their interval
widths. This allocation rule is heuristic; the
correctness guarantee holds for any nonnegative
allocation satisfying the above inequality.

\begin{proposition}\label{prop:cert}
For any $\eta \geq 0$ and any expansion budget,
Algorithm~\ref{alg:search}, using exact arithmetic,
returns a contingent plan $\pi$ and bounds $L,U$
satisfying
\[
L = w \cdot v^\pi(q) \leq V(q,w) \leq U.
\]
Furthermore, given a sufficiently large expansion budget,
the algorithm returns bounds satisfying $U-L \leq \eta$.
\end{proposition}
\begin{proof}
We proceed by induction on the maximum number of
remaining decisions. The initial bounds are valid by
construction, and the initial plan attains the lower
bound. For each expanded node, assuming that the bounds
at its successor nodes are valid, Equations~\eqref{eq:bellman}
and~\eqref{eq:action-bounds} imply that
$\ell_a \leq V_a(q,w) \leq u_a$ for each retained
action $a$. Furthermore, $\ell_a$ is attained by a
feasible contingent plan. Since $L$ never decreases,
no pruned action can have value exceeding the final
value of $L$. Thus the returned bounds are valid and
the returned plan attains $L$, regardless of the
expansion budget.

Now suppose that the expansion budget is sufficiently
large that it is never exhausted, which is possible
since the search tree is finite. At the last decision,
expanding the node yields exact values for all retained actions.
At any earlier decision, each retained action either satisfies
$u_a \leq L+\eta$ or, by the induction hypothesis,
satisfies
\[
u_a-\ell_a \leq
\sum_y (U_{a,y}-L_{a,y})
\leq \sum_y \eta_{a,y} \leq \eta.
\]
Since $L \geq \ell_a$ for every retained action,
$U-L \leq \eta$.
\end{proof}
In particular, applying Algorithm~\ref{alg:search} at
$(q_0,b)$ with a sufficiently large expansion budget
computes an $\eta$-best response. Setting $\eta=0$
yields an exact best response.

\section{Theoretical Analysis}
\label{sec:theory}

The QMDP upper bound can overestimate the best-response
value because it allows player $p$ to condition future
actions on information that may never be obtained during
the game. We investigate when this overestimation occurs
and develop tighter upper bounds by quantifying the
advantage of having this additional information.

\subsection{Pairwise comparisons}
\label{sec:pair}

We say that a set of types $I \subseteq \{1,\ldots,m\}$
is \emph{compatible} at public state $q$ if there exists
a feasible contingent plan $\pi$ such that
$v_i^\pi(q)=F_i(q)$ for all $i \in I$. Otherwise, we
say that $I$ is \emph{incompatible}.
Let $D_i^\pi(q)$ denote the payoff loss from following
a contingent plan $\pi$ instead of an optimal plan
given knowledge of type $i$, i.e.,
\[
D_i^\pi(q) = F_i(q) - v_i^\pi(q).
\]
Consider a contingent plan $\pi$ that initially takes
action $a$ and subsequently follows plan $\pi_y$ upon
receiving signal $y$. By Equation~\eqref{eq:full} and
the definition of $g_i(q,a)$, we have
\begin{equation}
\label{eq:loss}
D_i^\pi(q) = g_i(q,a) +
\sum_y p_i(y \mid q,a)D_i^{\pi_y}(q_y).
\end{equation}
Total payoff loss is the sum of the initial action opportunity
cost and the expected payoff loss
from subsequent decisions.

Let $D(q,w)$ denote the minimum weighted payoff loss
over all feasible contingent plans, i.e.,
\[
D(q,w) = \min_\pi \sum_{i=1}^m w_i D_i^\pi(q)
= H(q,w)-V(q,w).
\]
For a fixed initial action $a$, the immediate expected
payoff is identical regardless of whether the opposing
type is subsequently revealed. Therefore, by
Equations~\eqref{eq:bellman} and~\eqref{eq:qmdp},
\begin{equation}
\label{eq:gap}
U_a(q,w)-V_a(q,w)
= \sum_y D(q_y,w^{a,y}).
\end{equation}

Since $D_i^\pi(q) \geq 0$ for all $i$ and $\pi$,
$D(q,w)=0$ if and only if the set of types
$\{i:w_i>0\}$ is compatible at $q$. Thus, the QMDP
upper bound for action $a$ is tight if and only if
the set of types with positive posterior probability
is compatible at every successor node reached with
positive probability.

We now develop a method for detecting incompatibility
by considering pairs of types. For each pair of types
$i<j$, we compute a lower bound $C_{ij}(q)$
on the sum of payoff losses incurred by following
a common contingent plan for both types.

For each state $q$, action $a$, and signal $y$, let
\[
\rho_{ij}(y \mid q,a) =
\min\{p_i(y \mid q,a),p_j(y \mid q,a)\}.
\]
We compute the quantities in reverse
topological order:
\begin{equation}
\label{eq:pair}
\begin{aligned}
E_{ij}^{a,0}(q) &=
\sum_y \rho_{ij}(y \mid q,a) C_{ij}(q_y), \\
C_{ij}(q) &= \min_{a \in A_q}
\{g_i(q,a)+g_j(q,a)+E_{ij}^{a,0}(q)\}.
\end{aligned}
\end{equation}

The minimum in the definition of $\rho_{ij}$ allows
us to apply the same probability weight to the
continuation losses of both types without
overestimating either contribution, since all
payoff losses are nonnegative.
Only signals that can occur under both types contribute
to $E_{ij}^{a,0}(q)$, since a signal that rules out one
type eliminates the need to follow a common
continuation plan for both types.

\begin{lemma}
\label{lem:pair}
For any public state $q$, pair of types $i,j$ with
$i<j$, and feasible contingent plan $\pi$,
\[
D_i^\pi(q)+D_j^\pi(q) \geq C_{ij}(q).
\]
Furthermore, $C_{ij}(q)=0$ iff
$\{i,j\}$ is compatible at $q$.
\end{lemma}

\begin{proof}
We proceed by induction on the maximum number of
remaining decisions. Consider a plan $\pi$ with initial
action $a$ and continuation plans $\pi_y$.
By Equation~\eqref{eq:loss} and the nonnegativity of
payoff losses,
\begin{align*}
&D_i^\pi(q)+D_j^\pi(q) \\
&\geq g_i(q,a)+g_j(q,a) \\
&\quad + \sum_y \rho_{ij}(y \mid q,a)
\left(D_i^{\pi_y}(q_y)+D_j^{\pi_y}(q_y)\right) \\
&\geq g_i(q,a)+g_j(q,a)+E_{ij}^{a,0}(q) \\
&\geq C_{ij}(q),
\end{align*}
where the second inequality follows from the induction
hypothesis. At the last decision, the summation is empty
and the result follows immediately.

If $\{i,j\}$ is compatible at $q$, there exists a plan
for which both payoff losses are zero. Since
$C_{ij}(q) \geq 0$, the first part of the lemma implies
that $C_{ij}(q)=0$.

Conversely, suppose that $C_{ij}(q)=0$. Since all
terms in Equation~\eqref{eq:pair} are nonnegative,
there exists an action $a$ that is optimal for both
types and satisfies $C_{ij}(q_y)=0$ for every signal
$y$ that can occur under both types. By the induction
hypothesis, a common optimal continuation plan exists
for each such signal. For signals that can occur under
only one type, we select an optimal continuation plan
for that type. For signals that cannot occur under either type, we select an arbitrary feasible continuation plan. 
Combining these continuation plans with
action $a$ yields a feasible plan that is optimal for
both types.
\end{proof}

By Lemma~\ref{lem:pair}, for any pair of types $i<j$
and any feasible contingent plan $\pi$, we have
\[
w_i D_i^\pi(q)+w_j D_j^\pi(q)
\geq \min\{w_i,w_j\}C_{ij}(q).
\]
We can obtain a lower bound on $D(q,w)$ by summing
these bounds over disjoint pairs of types. The strongest
such bound can be computed by solving a maximum-weight
matching problem on a complete graph with one vertex
for each type and edge weights
$\min\{w_i,w_j\}C_{ij}(q)$. Let
\[
M(q,w) = \max_{\mathcal{M}}
\sum_{(i,j)\in\mathcal{M}}
\min\{w_i,w_j\}C_{ij}(q),
\]
where the maximum is taken over all matchings
$\mathcal{M}$ of this graph.

We can obtain a potentially stronger bound by allowing
each type's weight to be distributed across multiple
pairs. Let $x_{ij}$ denote the weight allocated to
the pair of types $i,j$. Consider the following linear
program:
\begin{equation}
\label{eq:lp}
\begin{aligned}
\mathcal{P}(C,w) = \max_{x \geq 0} \quad
& \sum_{i<j} x_{ij} C_{ij} \\
\text{subject to} \quad
& \sum_{j<i} x_{ji} + \sum_{j>i} x_{ij}
\leq w_i \quad \forall i.
\end{aligned}
\end{equation}
Let $P(q,w)=\mathcal{P}(C(q),w)$. By
Lemma~\ref{lem:pair}, for any feasible contingent
plan $\pi$ and feasible solution $x$ to
Equation~\eqref{eq:lp},
\begin{align*}
\sum_{i<j} x_{ij} C_{ij}(q)
&\leq \sum_{i<j} x_{ij}
\left(D_i^\pi(q)+D_j^\pi(q)\right) \\
&\leq \sum_i w_i D_i^\pi(q).
\end{align*}
Furthermore, any matching induces a feasible solution
to the linear program by setting
$x_{ij}=\min\{w_i,w_j\}$ for each matched pair and
$x_{ij}=0$ otherwise. Therefore,
\[
M(q,w) \leq P(q,w) \leq D(q,w).
\]

More generally, suppose that $J(q,w)$ is any function
satisfying $0 \leq J(q,w) \leq D(q,w)$ for all $q$
and $w$. By Equation~\eqref{eq:gap}, we can obtain
improved upper bounds on $V_a(q,w)$ and $V(q,w)$,
respectively, as follows:
\begin{equation}
\label{eq:correct}
\begin{aligned}
\bar U_a^J(q,w) &=
U_a(q,w)-\sum_y J(q_y,w^{a,y}), \\
\mathcal{U}[J](q,w) &=
\max_{a \in A_q} \bar U_a^J(q,w).
\end{aligned}
\end{equation}
In particular, either $M$ or $P$ can be used in place
of $J$ to obtain upper bounds for Algorithm~\ref{alg:search}.

We now show that, under a uniqueness assumption,
pairwise comparisons suffice to detect every strict
overestimate of the QMDP upper bound.

\begin{theorem}
\label{thm:pair}
For every public state $q$ and nonnegative weight
vector $w$,
\[
V(q,w) \leq \mathcal{U}[P](q,w)
\leq \mathcal{U}[M](q,w) \leq U^Q(q,w).
\]
Suppose that for each type $i$ with $w_i>0$, there
is a unique optimal action given knowledge of $i$
at every subsequent decision reachable from $q$
under type $i$. Then
\begin{align*}
V(q,w) < U^Q(q,w)
&\iff \mathcal{U}[P](q,w) < U^Q(q,w) \\
&\iff \mathcal{U}[M](q,w) < U^Q(q,w).
\end{align*}
\end{theorem}

Thus, under the uniqueness assumption, the pairwise
bounds are guaranteed to strictly improve upon the
QMDP upper bound whenever it is not tight. However,
they need not recover the exact best-response value.

\begin{proof}
The inequalities follow immediately from
Equations \eqref{eq:gap} and~\eqref{eq:correct} and
the fact that $0 \leq M(q,w) \leq P(q,w) \leq D(q,w)$.
We first show by induction on the maximum number of
remaining decisions that, under the uniqueness assumption,
any set of types having positive posterior probability
at a reachable continuation decision is compatible if
every pair of types in the set is compatible. 
Since each type has a unique optimal action,
pairwise compatibility implies that all types have the
same optimal action $a$. At the last decision, this
establishes compatibility. Otherwise, consider any signal
$y$ following action $a$. Any two types under which $y$
has positive probability must be compatible at $q_y$,
since their common optimal plan must initially take
action $a$ and prescribe an optimal continuation for
both types following $y$. By the induction hypothesis,
the set of remaining types is compatible at $q_y$.
Combining these continuation plans with action $a$
establishes compatibility of the entire set.

Now suppose that $V(q,w)<U^Q(q,w)$. For every action
$a$ satisfying $U_a(q,w)=U^Q(q,w)$, we have
$V_a(q,w)<U_a(q,w)$. By Equation~\eqref{eq:gap},
there exists a signal $y$ for which
$D(q_y,w^{a,y})>0$. Thus, the set of types with positive
weight at this successor is incompatible and therefore
contains an incompatible pair $i,j$. By
Lemma~\ref{lem:pair}, $C_{ij}(q_y)>0$, implying that
$M(q_y,w^{a,y})>0$. Consequently,
$\bar U_a^M(q,w)<U^Q(q,w)$ for every maximizing action.
All other actions already have upper bounds strictly
below $U^Q(q,w)$. It follows that
$\mathcal{U}[M](q,w)<U^Q(q,w)$.
The remaining implications follow from the inequalities
established above.
\end{proof}

\begin{corollary}
\label{cor:exact}
Under the uniqueness assumption of
Theorem~\ref{thm:pair}, if
$\mathcal{U}[M](q,w)=U^Q(q,w)$, there exists an
optimal contingent plan whose decisions following
the initial action depend only on the current public
state and the support of the posterior distribution
over opposing types.
\end{corollary}

\begin{proof}
Let $a$ be an action attaining
$\mathcal{U}[M](q,w)$. Since
\[
\bar U_a^M(q,w) \leq U_a(q,w) \leq U^Q(q,w),
\]
both inequalities must hold with equality. Therefore,
by Equation~\eqref{eq:correct},
$M(q_y,w^{a,y})=0$ for every signal $y$.
By Lemma~\ref{lem:pair}, every pair of types having
positive weight following signal $y$ is compatible
at $q_y$. By the proof of Theorem~\ref{thm:pair},
the entire set of such types is compatible.
Thus, following action $a$, at each subsequent decision
we select the common optimal action for all remaining
types and eliminate types under which the observed
signal has zero probability. The resulting contingent
plan attains $U^Q(q,w)=V(q,w)$.
\end{proof}
Note that determining whether the QMDP upper bound
is tight under the uniqueness assumption does not
require solving a maximum-weight matching problem.
It suffices to check if there exists a
QMDP-maximizing action for which every pair of types
with positive weight at each successor is compatible.

The LP formulation can yield a strictly tighter bound
than maximum-weight matching. Consider a final decision
at state $q$ between two actions, $L$ and $R$, with
three possible opposing types and belief
$w=(1/2,1/4,1/4)$. Action $L$ yields a payoff of one
against type 1 and zero otherwise, while action $R$
yields a payoff of zero against type 1 and one otherwise.
Thus, $C_{12}(q)=C_{13}(q)=1$ and $C_{23}(q)=0$.
Since a matching can contain at most one edge,
$M(q,w)=1/4$. However, the feasible LP solution
$x_{12}=x_{13}=1/4$, $x_{23}=0$ yields
$P(q,w)=1/2=D(q,w)$.

The pairwise bounds can also capture the effects of
imperfect information arbitrarily far into the future.
Consider a game with two equally likely opposing types
in which player $p$ must take a sequence of $k+1$
forced actions, each yielding zero payoff and no
information, before guessing the opposing type.
A correct guess yields a payoff of one and an incorrect
guess yields zero. The optimal expected payoff is $1/2$,
while the QMDP upper bound is one. Even performing $k$
additional Bellman backups starting from the QMDP upper
bound yields an upper bound of one, since the opposing
type is still assumed to be revealed before the final
decision.

However, $C_{12}(q)=1$ at the final decision, and
Equation~\eqref{eq:pair} implies that $C_{12}(q)=1$
at every preceding state. Thus, both pairwise bounds
recover the exact best-response value of $1/2$ at
the initial state.

\subsection{The effect of ties}
\label{sec:ties}

The uniqueness assumption in Theorem~\ref{thm:pair}
is necessary for the result to hold in general.
Consider a game with three equally likely opposing
types in which player $p$ initially takes a forced
action yielding zero payoff and no information,
followed by a final decision between three actions.
Against type $i$, action $i$ yields a payoff of zero
and each of the other two actions yields a payoff
of one.

Every pair of types is compatible at the final decision,
since there is an action yielding a payoff of one
against both types. However, the set of all three
types is incompatible, since no action yields a payoff
of one against all three types. Thus, at the initial
state,
\[
\thickmuskip=3.5mu
V(q_0,b) = \frac{2}{3} <
\mathcal{U}[P](q_0,b) = \mathcal{U}[M](q_0,b)
= U^Q(q_0,b) = 1.
\]

This example raises a natural question. How many types
must be considered simultaneously to guarantee detection
of incompatibility when optimal actions are not necessarily
unique?

Consider a set of types $I$ at public state $q$.
We say that a decision is \emph{tied} if at least one
type in $I$ that remains possible at that decision
has multiple optimal actions given knowledge of the type.
Let $d$ denote the maximum number of tied decisions
along any possible path starting from $q$, including
the decision at $q$, where we consider all legal
action choices. Let $A_{\max} \geq 2$ be an upper
bound on the number of actions available to player $p$
at any public state.

\begin{theorem}
\label{thm:size}
Every incompatible set of types $I$ contains an
incompatible subset of cardinality at most
$\min\{|I|,2A_{\max}^d\}$. Furthermore, for every pair of integers
$A_{\max} \geq 2$ and $d \geq 0$, there exists a game
with an incompatible set of $2A_{\max}^d$ types for
which every proper subset is compatible.
\end{theorem}

In particular, when $d=0$, every incompatible set
contains an incompatible pair, recovering the
pairwise characterization used in the proof of
Theorem~\ref{thm:pair}.

\begin{proof}
We first establish the upper bound by induction on
the maximum number of remaining decisions.

Suppose that the current decision is not tied.
If two types have different optimal actions, they
constitute an incompatible pair. Otherwise, all types
have the same unique optimal action $a$. Since $I$
is incompatible, there must exist a signal $y$ following
$a$ for which the set of remaining types is incompatible
at $q_y$. By the induction hypothesis, this set contains
an incompatible subset of cardinality at most
$2A_{\max}^d$. This subset is also incompatible at $q$,
since every type in the subset requires action $a$.

Now suppose that the current decision is tied.
For each action $a \in A_q$, we construct a subset
$I_a \subseteq I$ for which no plan beginning with $a$
is optimal for every type in $I_a$. If $a$ is suboptimal
for some type, we let $I_a$ consist of that type alone.
Otherwise, there must exist a signal $y$ following $a$
for which the set of remaining types is incompatible
at $q_y$. Since the current decision is tied, at most
$d-1$ tied decisions remain along any subsequent path.
By the induction hypothesis, we can choose $I_a$ to
be an incompatible subset at $q_y$ of cardinality at
most $2A_{\max}^{d-1}$. Since every type in $I_a$ assigns positive probability
to signal $y$ following action $a$, no plan beginning
with $a$ can be optimal for every type in $I_a$.

The union $\bigcup_{a \in A_q} I_a$ is incompatible
at $q$, since every possible initial action is excluded
by at least one subset. Its cardinality is at most
\[
A_{\max} \cdot 2A_{\max}^{d-1} = 2A_{\max}^d.
\]
At the last decision, the same arguments apply without
requiring any continuation plans.

To establish tightness, consider a game in which the
opposing type is a string of $d+1$ symbols. Each of
the first $d$ symbols belongs to an alphabet of size
$A_{\max}$, and the final symbol is binary. Player $p$
sequentially guesses the symbols of the string. An
incorrect guess yields a payoff of one and terminates
the game. A correct guess yields a payoff of zero and
the game continues unless the final symbol has been
guessed. No additional information is revealed.

A player who knows the opposing type can always obtain
a payoff of one. At each of the first $d$ decisions,
every action is optimal given knowledge of the type,
since the player can always make an incorrect guess
at a subsequent decision. At the final decision,
the optimal action is unique.

Every deterministic contingent plan specifies a
sequence of guesses along the path on which the game
continues and therefore obtains a payoff of zero
against exactly one type and one against every other
type. Consequently, the entire set of $2A_{\max}^d$
types is incompatible. However, removing any type
allows the player to guess the corresponding string,
obtaining a payoff of one against every remaining
type. Thus every proper subset is compatible.
\end{proof}

Theorem~\ref{thm:size} also has implications for
approaches that approximate the value function using
convex interpolation. In particular, the LP in
Equation~\eqref{eq:lp} can be interpreted as decomposing
a belief $b$ into a convex combination of pure beliefs
and uniform beliefs over pairs of types. Each pair
$\{i,j\}$ is assigned coefficient $2x_{ij}$, and the
remaining probability assigned to each type is allocated
to the corresponding pure belief.

More generally, consider a collection of beliefs
$b^1,\ldots,b^r$ such that
\[
b=\sum_{j=1}^r \lambda_j b^j,
\]
where $\lambda_j \geq 0$ and $\sum_j\lambda_j=1$.
By convexity of the value function,
\[
V(q,b) \leq \sum_{j=1}^r \lambda_j V(q,b^j).
\]
The following result establishes a limitation of
this approach.

\begin{proposition}
\label{prop:interpolation}
Suppose that the smallest incompatible subset of
the support of a belief $b$ at state $q$ has
cardinality $k$. For any convex decomposition
$b=\sum_j \lambda_j b^j$ in which each $b^j$
has support of cardinality less than $k$,
\[
\sum_j \lambda_j V(q,b^j)=H(q,b).
\]
\end{proposition}

\begin{proof}
For every $j$ with $\lambda_j>0$, the support of
$b^j$ is contained in the support of $b$. Since
its cardinality is less than $k$, it is compatible.
Consequently, $V(q,b^j)=H(q,b^j)$. By linearity
of $H$ in the belief,
\[
\sum_j \lambda_j V(q,b^j)
=\sum_j \lambda_j H(q,b^j)
=H(q,b).
\]
\end{proof}

Thus, even knowledge of the exact value function
at every belief supported on fewer than $k$ types
is insufficient to improve upon the fully informed
upper bound using convex interpolation alone.

\subsection{Tighter bounds from a common action}
\label{sec:action}

One limitation of the pairwise approach is that the
minimization in Equation~\eqref{eq:pair} is performed
independently for each pair of types, potentially
resulting in different optimal actions for different
pairs. However, any feasible contingent plan must
prescribe the same initial action for all types.

Let $G(q,w)$ denote the minimum weighted opportunity
cost of taking a common initial action, i.e.,
\[
G(q,w) = \min_{a \in A_q}
\sum_{i=1}^m w_i g_i(q,a).
\]
Since $G(q,w)=H(q,w)-U^Q(q,w)$, we have
$G(q,w) \leq D(q,w)$. Thus, $G$ provides an
alternative lower bound on the payoff loss that
can be used in Equation~\eqref{eq:correct}.

In the three-action example in
Section~\ref{sec:ties}, at the final decision we have
$P(q,w)=0$, whereas $G(q,w)=1/3=D(q,w)$.

Clearly, $\max\{P(q,w),G(q,w)\}$ is also a lower bound
on $D(q,w)$. However, simply adding the two bounds
could double-count payoff losses. We can combine
the two approaches by accounting for the full
opportunity cost of the initial action and applying
the pairwise LP only to subsequent payoff losses.

Recall that $E_{ij}^{a,0}(q)$, defined in
Equation~\eqref{eq:pair}, provides a lower bound on
the sum of the subsequent payoff losses for types
$i$ and $j$ following initial action $a$. Let
$E^{a,0}(q)$ denote the matrix of these values.
We define
\begin{equation}
\label{eq:action0}
J_0(q,w) = \min_{a \in A_q}
\left\{
\sum_{i=1}^m w_i g_i(q,a)
+ \mathcal{P}(E^{a,0}(q),w)
\right\}.
\end{equation}

By performing the minimization over actions outside
the linear program, we ensure that the same initial
action is selected for all types while still accounting
for incompatibility at subsequent decisions.

We can further improve this bound by accounting for
differences in the probabilities of receiving each
signal under the two types. In particular,
$E_{ij}^{a,0}(q)$ weights all subsequent payoff losses
by the smaller of the two signal probabilities.
We can obtain a stronger bound by retaining the
individual probabilities when computing the opportunity
costs at the next decision.

For each pair of types $i<j$, initial action $a$, and
signal $y$, let $x_y=p_i(y \mid q,a)$ and
$z_y=p_j(y \mid q,a)$. We compute the following quantities
in reverse topological order:
\begin{align}
R_{ij}^u(q_y;x_y,z_y)
&= x_yg_i(q_y,u)+z_y g_j(q_y,u) \nonumber\\
&\quad + \min\{x_y,z_y\}E_{ij}^{u,*}(q_y), \nonumber\\
E_{ij}^{a,*}(q)
&= \sum_y \min_{u \in A_{q_y}}
R_{ij}^u(q_y;x_y,z_y).
\label{eq:residual}
\end{align}
Here $u$ denotes the action taken following signal $y$.
At the final decision, $E_{ij}^{a,*}(q)=0$.

Replacing $E^{a,0}(q)$ with $E^{a,*}(q)$ in
Equation~\eqref{eq:action0} gives
\begin{equation}
\label{eq:actionstar}
J_*(q,w) = \min_{a \in A_q}
\left\{
\sum_{i=1}^m w_i g_i(q,a)
+ \mathcal{P}(E^{a,*}(q),w)
\right\}.
\end{equation}

The following result establishes the validity of these
bounds and their relationship to the previously
introduced bounds.

\begin{theorem}
\label{thm:order}
For every public state $q$ and nonnegative weight
vector $w$,
\[
\max\{P(q,w),G(q,w)\}
\leq J_0(q,w)
\leq J_*(q,w)
\leq D(q,w).
\]
Consequently,
\begin{align*}
V(q,w)
&\leq \mathcal{U}[J_*](q,w) \\
&\leq \mathcal{U}[J_0](q,w) \\
&\leq \min\{\mathcal{U}[P](q,w),
\mathcal{U}[G](q,w)\}.
\end{align*}
\end{theorem}

\begin{proof}
We first show that $J_*(q,w) \leq D(q,w)$.
For a contingent plan $\pi$ with initial action $a$,
let
\[
T_i^\pi(q) = D_i^\pi(q)-g_i(q,a)
\]
denote the expected payoff loss from subsequent
decisions given type $i$. We show by backward induction
that
\begin{equation}
\label{eq:futureloss}
E_{ij}^{a,*}(q) \leq T_i^\pi(q)+T_j^\pi(q).
\end{equation}
At the final decision, both sides are zero. Otherwise,
consider a signal $y$ and let $u$ be the initial action
of the continuation plan $\pi_y$. The contribution
of signal $y$ to $T_i^\pi(q)+T_j^\pi(q)$ is
\begin{align*}
&x_y g_i(q_y,u)+z_y g_j(q_y,u) \\
&\quad + x_y T_i^{\pi_y}(q_y)
+ z_y T_j^{\pi_y}(q_y).
\end{align*}
By nonnegativity and the induction hypothesis, the
sum of the last two terms is at least
$\min\{x_y,z_y\}E_{ij}^{u,*}(q_y)$.
Thus, the contribution of signal $y$ is at least
$R_{ij}^u(q_y;x_y,z_y)$. Minimizing over $u$ and
summing over signals establishes
Equation~\eqref{eq:futureloss}.

By the constraints of the LP in Equation~\eqref{eq:lp},
\[
\mathcal{P}(E^{a,*}(q),w)
\leq \sum_i w_i T_i^\pi(q).
\]
Adding the immediate opportunity costs and minimizing
over all feasible contingent plans gives
$J_*(q,w) \leq D(q,w)$.

We next show that $J_0(q,w) \leq J_*(q,w)$.
By backward induction,
$E_{ij}^{a,*}(q) \geq E_{ij}^{a,0}(q)$.
Both quantities are zero at the final decision.
Otherwise, by the induction hypothesis,
\begin{align*}
&R_{ij}^u(q_y;x_y,z_y) \\
&\geq \min\{x_y,z_y\}
\left(g_i(q_y,u)+g_j(q_y,u)
+E_{ij}^{u,0}(q_y)\right) \\
&\geq \min\{x_y,z_y\}C_{ij}(q_y).
\end{align*}
Minimizing over $u$ and summing over signals proves
the desired inequality between the two quantities.
The result follows from monotonicity of the LP
objective value in its coefficients.

Finally, $G(q,w) \leq J_0(q,w)$ follows immediately
from the nonnegativity of the LP objective value.
To show that $P(q,w) \leq J_0(q,w)$, observe that
for every action $a$,
\[
C_{ij}(q) \leq g_i(q,a)+g_j(q,a)+E_{ij}^{a,0}(q).
\]
Multiplying by $x_{ij}$ and summing over all pairs
gives, for any feasible LP solution,
\begin{align*}
\sum_{i<j} x_{ij} C_{ij}(q)
&\leq \sum_i w_i g_i(q,a) \\
&\quad + \mathcal{P}(E^{a,0}(q),w).
\end{align*}
Maximizing over feasible LP solutions and minimizing
over actions gives $P(q,w) \leq J_0(q,w)$.

The inequalities between the upper bounds follow
from Equation~\eqref{eq:correct}.
\end{proof}

\begin{proposition}
\label{prop:zero}
For every public state $q$ and nonnegative weight
vector $w$, $J_0(q,w)=0$ if and only if
$J_*(q,w)=0$.
\end{proposition}

\begin{proof}
We first show by backward induction that
\[
E_{ij}^{a,0}(q)=0
\iff E_{ij}^{a,*}(q)=0
\]
for every pair of types $i<j$ and action $a$.
Both quantities are zero at the final decision.

Consider a signal $y$ and let $x_y=p_i(y\mid q,a)$
and $z_y=p_j(y\mid q,a)$. If either probability is
zero, the contribution of $y$ to both quantities is
zero, since an optimal action can be selected for
the remaining type.

Otherwise, by Equation~\eqref{eq:residual}, the
contribution of $y$ to $E_{ij}^{a,*}(q)$ is zero
if and only if there exists an action $u$ satisfying
\[
g_i(q_y,u)=g_j(q_y,u)=E_{ij}^{u,*}(q_y)=0.
\]
By the induction hypothesis and
Equation~\eqref{eq:pair}, this is equivalent to
$C_{ij}(q_y)=0$, which holds if and only if the
contribution of $y$ to $E_{ij}^{a,0}(q)$ is zero.
Since all contributions are nonnegative, the
equivalence follows.

The optimal objective value of the LP in
Equation~\eqref{eq:lp} is zero if and only if
every pair of types with positive weights has
a zero objective coefficient. Consequently,
\[
\mathcal{P}(E^{a,0}(q),w)=0
\iff
\mathcal{P}(E^{a,*}(q),w)=0.
\]
Since the immediate opportunity costs are identical
in Equations~\eqref{eq:action0} and
\eqref{eq:actionstar}, the result follows.
\end{proof}

Although $J_0$ and $J_*$ are positive under precisely
the same conditions, $J_*$ can provide a strictly
tighter bound than $J_0$.

Consider a game with two equally likely opposing types.
Following an initial forced action yielding zero payoff
and no information, player $p$ undergoes a compulsory
test that succeeds with probability one against type 1
and probability $1/4$ against type 2. Failure terminates
the game with zero payoff. Upon success, player $p$
guesses the opposing type. A correct guess yields a
payoff of $1/4$ against type 1 and one against type 2,
while an incorrect guess yields zero. Either guess yields an expected payoff of $1/8$
from the initial state, since
$(1/2)(1)(1/4)=(1/2)(1/4)(1)=1/8$.
Thus, the optimal best-response value is $1/8$.

The QMDP upper bound at the initial state is $1/4$.
Since the pairwise cost at the final decision is $1/4$,
both $P$ and $J_0$ yield a deduction of
$(1/2)(1/4)(1/4)=1/32$ at the test. However, $J_*$
accounts for the individual probabilities of success
and yields a deduction of
\[
\frac{1}{2}\min\left\{1\cdot\frac{1}{4},
\frac{1}{4}\cdot 1\right\}=\frac{1}{8}.
\]
Thus, the upper bound is reduced from $7/32$ to
the exact best-response value of $1/8$.

We now consider the computational complexity of computing
these bounds. Let $Y(q,a)$ denote the set of possible
nonterminal signals following action $a$ at state $q$,
and let
\[
K = \sum_{q \in Q}\sum_{a \in A_q}
\left(1+|Y(q,a)|\right).
\]
After averaging over the opponents' actions, computing
the fully informed values in Equation~\eqref{eq:full}
requires $O(mK)$ arithmetic operations. Computing the
pairwise bounds in Equation~\eqref{eq:pair} requires
$O(m^2K)$ operations, while computing the stronger
recursive bounds in Equation~\eqref{eq:residual}
requires $O(m^2 A_{\max} K)$ operations.
The latter requires storing
$O(m^2\sum_{q \in Q}|A_q|)$ values.

These quantities can be precomputed and reused across
all beliefs. Subsequently, evaluating either $J_0(q,w)$
or $J_*(q,w)$ requires solving at most $|A_q|$ linear
programs, each with $m$ capacity constraints and
$\binom{m}{2}$ variables. Consequently, computing $\mathcal{U}[J](q,w)$ for
$J \in \{J_0,J_*\}$ requires solving at most
$\sum_{a \in A_q}\sum_{y \in Y(q,a)} |A_{q_y}|$
such linear programs, since we evaluate $J$ at
each successor node. However, the forward search
can still require exponential time in the length of the
game, and the number of opposing type profiles can be
exponential in the number of players.

\subsection{The value of hidden information}
\label{sec:disagree}

We now derive both upper and lower bounds on the
advantage of observing the opposing type after the
initial action. These bounds depend on the extent to
which optimal policies for different types prescribe
different actions at histories that are consistent
with both types.

Fix an initial action $a$ at $(q_0,b)$ and, for each
type $i$, a deterministic policy $f_i$ satisfying
$f_i(q)\in\arg\max_{c\in A_q} Q_i(q,c)$ for every
$q\in Q$. Let $R$ be an upper bound on the
range of cumulative payoffs remaining at any subsequent
decision, over all feasible plans and outcomes.
Let $\Delta$ denote the minimum opportunity cost
$g_i(q,c)$ over all types $i$, reachable subsequent
decisions $q$ under type $i$, and actions
$c \neq f_i(q)$. We set $\Delta=0$ if there are
no such alternative actions. Assume that $m \geq 2$.

For a history $h$ ending at public state $q_h$
following the initial action, let
\[
w_i(h) = b_i \Pr_i(h \mid a,f_i)
\]
denote the joint probability of type $i$ and history
$h$ when player $p$ initially takes action $a$ and
subsequently follows policy $f_i$. For each pair
$i<j$, let $\mathcal{H}_{ij}$ denote the set of
histories $h$ satisfying $w_i(h)>0$, $w_j(h)>0$,
and $f_i(q_h)\neq f_j(q_h)$.

Since player $p$ remembers their previous actions,
no history in $\mathcal{H}_{ij}$ can be a proper
prefix of another history in $\mathcal{H}_{ij}$.
Thus, these histories correspond to the first
disagreement between the two policies. Define
\[
\Omega_a = \sum_{i<j}
\sum_{h \in \mathcal{H}_{ij}}
\min\{w_i(h),w_j(h)\}.
\]

\begin{theorem}
\label{thm:omega}
For any initial action $a \in A_{q_0}$,
\[
\frac{\Delta}{m-1}\Omega_a
\leq U_a(q_0,b)-V_a(q_0,b)
\leq R\Omega_a.
\]
Both bounds are tight.
\end{theorem}

Theorem~\ref{thm:omega} establishes that the value of
observing the opposing type can be bounded in terms of
the probabilities of histories at which the informed
optimal policies first disagree. Interestingly, neither
bound contains an explicit dependence on the length
of the game, although $R$ may depend on the horizon.

\begin{proof}
Fix a deterministic contingent plan $\pi$ with initial
action $a$. For each type $i$, let $\mathcal{D}_i$
denote the set of histories reached with positive
probability under $f_i$ at which $\pi$ first prescribes
a different action from $f_i$ following the initial
action. Let
\[
e_i = \sum_{h \in \mathcal{D}_i} w_i(h).
\]
Since $\pi$ and $f_i$ prescribe identical actions
prior to their first disagreement, the expected payoff
loss from following $\pi$ instead of the informed
optimal policies is
\[
U_a(q_0,b)-v(\pi) =
\sum_i \sum_{h \in \mathcal{D}_i}
w_i(h)D_i^{\pi_h}(q_h),
\]
where $\pi_h$ denotes the continuation plan prescribed
by $\pi$ following history $h$.

At each such history, the opportunity cost of the
action prescribed by $\pi$ is at least $\Delta$.
Furthermore, all subsequent opportunity costs are
nonnegative, and the total remaining payoff loss is
at most $R$. Therefore,
\begin{equation}
\label{eq:departure}
\Delta \sum_i e_i
\leq U_a(q_0,b)-v(\pi)
\leq R \sum_i e_i.
\end{equation}

Consider any pair of types $i<j$ and history
$h \in \mathcal{H}_{ij}$. The plan $\pi$ must
disagree with at least one of $f_i$ and $f_j$
at or before $h$. Since no history in
$\mathcal{H}_{ij}$ is a proper prefix of another,
it follows that
\[
\sum_{h \in \mathcal{H}_{ij}}
\min\{w_i(h),w_j(h)\} \leq e_i+e_j.
\]
Summing over all pairs gives
\[
\Omega_a \leq \sum_{i<j}(e_i+e_j)
= (m-1)\sum_i e_i.
\]
Combining this inequality with
Equation~\eqref{eq:departure} and choosing $\pi$
to be an optimal plan with initial action $a$
establishes the lower bound.

To establish the upper bound, consider the plan $\pi$
that, at each subsequent history $h$, selects a type
$j$ maximizing $w_j(h)$, breaking ties deterministically,
and takes action $f_j(q_h)$.

For each $h \in \mathcal{D}_i$, the selected type $j$
satisfies $w_j(h) \geq w_i(h)>0$ and
$f_j(q_h) \neq f_i(q_h)$. Thus, the corresponding
term in $\Omega_a$ is exactly $w_i(h)$. Furthermore,
each term in $\Omega_a$ is counted at most once,
since only one type is selected at each history.
Therefore,
\[
\sum_i e_i \leq \Omega_a.
\]
Since $V_a(q_0,b) \geq v(\pi)$, the upper bound
follows from Equation~\eqref{eq:departure}.

To establish tightness, consider a game with $m$ types
in which a forced initial action reveals no information
and yields zero payoff, followed by a final decision
between two actions, $a_1$ and $a_2$. Type 1 has probability
$\alpha$, where $0<\alpha\leq 1/m$, and each remaining
type has probability $(1-\alpha)/(m-1)$. Action $a_1$
yields a payoff of $R$ against type 1 and zero otherwise,
while action $a_2$ yields zero against type 1 and $R$
otherwise.

In this game, $\Delta=R$ and
$\Omega_a=(m-1)\alpha$, since the informed optimal
policy for type 1 disagrees with that of every other
type. Furthermore,
\[
U_a(q_0,b)-V_a(q_0,b)
= R\alpha
= \frac{\Delta}{m-1}\Omega_a,
\]
establishing tightness of the lower bound. When $m=2$,
the upper bound is also attained.
\end{proof}

Although computing $\Omega_a$ directly may require
enumerating exponentially many histories, we can
efficiently compute an upper bound on $\Omega_a$
by replacing the minimum of two probabilities with
their geometric mean. Define
\[
\bar{\Omega}_a =
\sum_{i<j}\sum_{h \in \mathcal{H}_{ij}}
\sqrt{w_i(h)w_j(h)}.
\]
Since $\min\{x,z\}\leq\sqrt{xz}$ for all nonnegative
$x,z$, Theorem~\ref{thm:omega} implies that
\[
V_a(q_0,b) \geq U_a(q_0,b)-R\bar{\Omega}_a.
\]

For each pair of types $i<j$, we compute $B_{ij}(q)$
in reverse topological order. If $f_i(q)\neq f_j(q)$,
we set $B_{ij}(q)=1$. Otherwise, letting
$c=f_i(q)=f_j(q)$, we set
\[
B_{ij}(q)=\sum_y
\sqrt{p_i(y\mid q,c)p_j(y\mid q,c)}
B_{ij}(q_y).
\]
It follows that
\begin{align*}
\bar{\Omega}_a
&= \sum_{i<j}\sqrt{b_i b_j}
\sum_y \sqrt{p_i(y\mid q_0,a)p_j(y\mid q_0,a)}
B_{ij}(q_y).
\end{align*}

Since the recursion terminates whenever the two
policies first disagree, each history in
$\mathcal{H}_{ij}$ contributes exactly once to the
sum. Thus, we can compute $\bar{\Omega}_a$ for all
initial actions in $O(m^2K)$ arithmetic and square-root
operations.

\subsection{Generalization to POMDPs}
\label{sec:scope}

\textls[18]{Our approach applies more generally to finite-horizon}
POMDPs in which the uncertainty concerns a fixed hidden
parameter. For example, consider a sequential diagnostic
problem in which the hidden parameter represents an
unknown fault, actions correspond to diagnostic tests
or interventions, and observations correspond to test
results. The pairwise bounds account for the payoff
loss resulting from uncertainty between faults requiring
different interventions.

Although we have assumed that the graph of publicly
observable state transitions is acyclic, this assumption
can be satisfied in any finite-horizon problem by
including the current time period in the public state.

Our setting is a special case of a
\emph{posterior-deterministic POMDP}%
~\cite{Fijalkow26:Approximating}, in which the
subsequent state is uniquely determined by the
current state, action, and observation. In our
setting, given the current state $(q,i)$, action $a$,
and signal $y$, the subsequent state is $(q_y,i)$.

Two existing approaches for computing upper bounds
in POMDPs are the fast informed bound
(FIB)~\cite{Hauskrecht00:Value} and the tighter
informed bound (TIB)~\cite{Krale25:Tighter}.
The following result establishes the relationship
between these bounds and our approach.

\begin{proposition}
\label{prop:fib}
For finite-horizon POMDPs with a persistent hidden
type and an observable public state, FIB and TIB
coincide with $\mathcal{U}[G]$. Consequently,
both $\mathcal{U}[J_0]$ and $\mathcal{U}[J_*]$
are at least as tight as FIB and TIB.
\end{proposition}

\begin{proof}
FIB computes action values using the values of
pure successor beliefs, while TIB uses the values
of beliefs obtained after taking an action and
receiving an observation starting from a pure
belief. Since the hidden type remains fixed and
the subsequent public state is observed, these
successor beliefs are also pure.

By backward induction, both approaches assign
the fully informed action value $Q_i(q,a)$ to
action $a$ at public state $q$ when type $i$
is known with certainty. Thus, at a general belief
$b$, both approaches assign action $a$ the value
\[
b \cdot \bar r(q,a) +
\sum_y \max_{c \in A_{q_y}}
\sum_i b_i p_i(y \mid q,a)Q_i(q_y,c).
\]
By Equation~\eqref{eq:qmdp}, this equals
\[
b \cdot \bar r(q,a) +
\sum_y U^Q(q_y,b^{a,y}).
\]
Since $G(q,w)=H(q,w)-U^Q(q,w)$, this expression
is precisely $\bar U_a^G(q,b)$. Maximizing over
actions establishes the equivalence. The remaining
claim follows from Theorem~\ref{thm:order}.
\end{proof}

The improvement can be strict. In the example
following Theorem~\ref{thm:order}, both FIB and
TIB yield an upper bound of $1/4$, whereas
$\mathcal{U}[J_*]$ yields the exact value of $1/8$.

We can also generalize our approach to finite-horizon
POMDPs in which the hidden state evolves stochastically.
For example, in our game setting, an opponent may
follow a fixed strategy that depends on private
information acquired during play.

Let $q$ denote the observable component of the state
and $i$ the hidden component. We assume that the
available actions depend only on $q$. Any finite-horizon
POMDP with a common action set can be represented in
this form by including the time period in $q$ and all
observations in the signal $y$.

Let $K_i(y,k \mid q,a)$ denote the probability of
receiving signal $y$ and transitioning to hidden state
$k$ given current state $(q,i)$ and action $a$.
The belief update and fully informed action values
are now given by
\begin{equation}
\label{eq:general}
\begin{aligned}
w_k^{a,y} &= \sum_i w_i K_i(y,k \mid q,a), \\
Q_i(q,a) &= \bar r_i(q,a) +
\sum_{y,k} K_i(y,k \mid q,a) F_k(q_y).
\end{aligned}
\end{equation}

The QMDP upper bound now assumes that the current
hidden state is revealed at every decision following
the initial action. The Bellman equations and the guarantees of
Proposition~\ref{prop:cert} continue to hold with
the modified belief update and the following
generalization of Equation~\eqref{eq:plan}:
\[
\alpha_i^a = \bar r_i(q,a) +
\sum_{y,k} K_i(y,k \mid q,a)
v_k^{\pi_y}(q_y).
\]

We now generalize the recursive bound $J_*$ to this
setting. For each pair of hidden states $i<j$, action
$a$, and signal $y$, define the vector $h_{ij}^{a,y}$
with components
\[
(h_{ij}^{a,y})_k =
K_i(y,k \mid q,a)+K_j(y,k \mid q,a).
\]
This vector represents the unnormalized successor
weights obtained by assigning unit weight to each
of the two initial hidden states $i$ and $j$ and
zero weight to all other hidden states.

We compute the following quantities in reverse
topological order:
\begin{equation}
\label{eq:generalJ}
\begin{aligned}
E_{ij}^a(q) &=
\sum_y J(q_y,h_{ij}^{a,y}), \\
J(q,w) &= \min_{a \in A_q}
\left\{
\sum_i w_i g_i(q,a)
+ \mathcal{P}(E^a(q),w)
\right\}.
\end{aligned}
\end{equation}
At the final decision, $E_{ij}^a(q)=0$ for all
$i,j$, and $a$.

Although $J(q,w)$ is defined for arbitrary nonnegative
weight vectors $w$, computing the matrices $E^a(q)$
requires evaluating $J$ only at a finite collection
of weight vectors determined by the transition
probabilities.

\begin{proposition}
\label{prop:general}
For every public state $q$ and nonnegative weight
vector $w$,
\[
G(q,w) \leq J(q,w) \leq D(q,w).
\]
Consequently, $\mathcal{U}[J](q,w)$ is a valid upper
bound on $V(q,w)$. Furthermore, if the hidden state
remains fixed throughout the game, then
$J(q,w)=J_*(q,w)$.
\end{proposition}

\begin{proof}
For a contingent plan $\pi$ with initial action $a$
and continuation plans $\pi_y$, the payoff loss
decomposition in Equation~\eqref{eq:loss} becomes
\[
D_i^\pi(q) = g_i(q,a) +
\sum_{y,k} K_i(y,k \mid q,a) D_k^{\pi_y}(q_y).
\]
Let $D^\pi(q)=(D_1^\pi(q),\ldots,D_m^\pi(q))$.
We show by backward induction that $J(q,w) \leq D(q,w)$.
At the final decision, $J(q,w)=G(q,w)=D(q,w)$.
Otherwise, let $T_i^\pi(q)=D_i^\pi(q)-g_i(q,a)$
denote the expected payoff loss from subsequent
decisions. For any pair $i<j$, we have
\begin{align*}
T_i^\pi(q)+T_j^\pi(q)
&= \sum_y h_{ij}^{a,y} \cdot D^{\pi_y}(q_y) \\
&\geq \sum_y D(q_y,h_{ij}^{a,y}) \\
&\geq \sum_y J(q_y,h_{ij}^{a,y}) \\
&= E_{ij}^a(q),
\end{align*}
where the first inequality follows from the definition
of $D$ and the second follows from the induction
hypothesis.

By the capacity constraints of the LP in
Equation~\eqref{eq:lp},
\[
\mathcal{P}(E^a(q),w) \leq \sum_i w_i T_i^\pi(q).
\]
Adding the immediate opportunity costs and minimizing
over all feasible contingent plans gives
$J(q,w) \leq D(q,w)$. The inequality
$G(q,w) \leq J(q,w)$ follows from nonnegativity
of the LP objective value. Since
Equation~\eqref{eq:gap} continues to hold under the
generalized transition model, $\mathcal{U}[J](q,w)$
is a valid upper bound on $V(q,w)$.

Finally, suppose that the hidden state remains fixed.
Then
\[
K_i(y,k \mid q,a)
= p_i(y \mid q,a)\mathbf{1}_{\{k=i\}}.
\]
Thus, $h_{ij}^{a,y}$ has weight $x_y$ on type $i$,
weight $z_y$ on type $j$, and zero weight on all
other types. For any subsequent action $u$, the
corresponding LP therefore has value
\[
\mathcal{P}(E^u(q_y),h_{ij}^{a,y})
= \min\{x_y,z_y\}E_{ij}^u(q_y).
\]
Substituting into Equation~\eqref{eq:generalJ}
recovers the recursion in Equation~\eqref{eq:residual}.
Hence $J(q,w)=J_*(q,w)$.
\end{proof}

Although Proposition~\ref{prop:general} establishes
the validity of the generalized upper bound, the
guarantee of detecting every strict overestimate
under the uniqueness assumption of
Theorem~\ref{thm:pair} no longer holds.

Consider a game in which a forced initial action
leads to a known state. At this state, the only
available action causes an unobserved fair coin
to be flipped. The player must subsequently guess
the outcome of the coin flip, receiving a payoff
of one for a correct guess and zero otherwise.
All other payoffs are zero.

The optimal informed action is unique at every
decision, and the QMDP upper bound is one, whereas
the optimal expected payoff is $1/2$. However, at
the known state following the initial action, the
opportunity cost of the only available action is
zero. Furthermore, since only one hidden state has
positive weight, the LP in Equation~\eqref{eq:generalJ}
has objective value zero. Consequently,
\[
\mathcal{U}[J](q_0,b)=U^Q(q_0,b)=1>V(q_0,b)=1/2.
\]
The key distinction is that stochastic transitions
between hidden states can introduce uncertainty even
when the current hidden state is known with certainty.

\subsection{Computational complexity}
\label{sec:complexity}

Although the decision version of the optimal policy
problem for finite-horizon POMDPs is PSPACE-complete,
this result does not immediately establish hardness
for our setting, since the hidden component of the
state remains fixed throughout the game. We now show
that the best-response problem remains PSPACE-complete
even under substantial additional restrictions.

Consider the decision problem of determining whether
$V^* \geq B$ for a specified player $p$, private type
$t_p$, opposing strategy profile $\sigma_{-p}$, and
rational threshold $B$. We assume that the game and
opposing strategies are represented explicitly using
binary-encoded rational numbers.

\begin{theorem}
\label{thm:pspace}
The best-response decision problem is PSPACE-complete
even under the following restrictions:
\begin{itemize}
\item The game is two-player, zero-sum, and turn-based.
\item The only private information is a single
uniformly distributed bit observed by the opponent.
\item All actions are publicly observable.
\item State transitions are deterministic given the
joint action and independent of the private type.
\item Each player has at most two available actions
at each state.
\item The responding player receives a single terminal
payoff in $\{0,1\}$.
\item The threshold is $B=1/2$.
\item Whenever the opponent has two available actions,
each action is assigned probability in $[1/8,7/8]$
under either type.
\end{itemize}
\end{theorem}

\begin{proof}
We first establish membership in PSPACE for the
general setting. We can compute $V^*=V(q_0,b)$
by evaluating Equation~\eqref{eq:bellman} using
depth-first recursion. Since the graph of public
state transitions is acyclic, the recursion depth
is at most $|Q|$. At each level, we need only store
the current public state, weight vector, action and
signal indices, a running sum, and the maximum value
obtained over the actions considered so far.

It remains to show that all intermediate quantities
can be represented using polynomially many bits.
Let $D_0$ be the product of the denominators of all
entries in the conditional prior $b$ and the tables
of $\bar r_i(q,a)$ and $p_i(y \mid q,a)$ computed
in Equation~\eqref{eq:averaging}. Each entry in Equation~\eqref{eq:averaging} is a sum
of polynomially many products of polynomially many
explicitly represented rational numbers. Thus, each
entry has polynomial bit length. Since the number
of entries is also polynomial, $D_0$ has polynomial
bit length.

Each term contributing to the expected payoff of
a plan contains one prior probability, at most
$|Q|-1$ transition probabilities, and one payoff.
Thus, the denominators of all weights and partial
payoff sums divide $D_0^{|Q|+1}$. Furthermore,
the absolute value of any partial payoff sum is
bounded by
\[
|Q|\max_{i,q,a}|\bar r_i(q,a)|.
\]
Consequently, all intermediate quantities can be
represented exactly using polynomially many bits,
and the comparison of $V^*$ with $B$ can be performed
in polynomial space.

\textls[18]{To establish PSPACE-hardness, we reduce from the}
PSPACE-complete problem of determining the truth
of a quantified Boolean formula in prenex normal
form whose quantifier-free part is in
3-CNF~\cite{Hadzilacos25:Restricted}. Our construction
builds on a related product-based reduction for
multiple-environment MDPs~\cite{Raskin14:Multiple}.

Consider a quantified Boolean formula with $n$
variables, $u$ of which are universally quantified,
and $\ell$ clauses $C_1,\ldots,C_\ell$. We assume
without loss of generality that each clause contains
exactly three literal occurrences, since shorter
clauses can be padded by repeating literals.
The opponent's private type $h \in \{0,1\}$ is
drawn uniformly at random.

For each clause $C_j$, let $p_j$ be the $j$th
odd prime and define
\[
d_j = 2^{\lceil \log_2 p_j \rceil}, \qquad
\rho_j = \frac{p_j}{d_j}, \qquad
k_j = \frac{\rho_j}{2}.
\]
Note that $1/2 < \rho_j < 1$.

Our construction uses a sequence of tests, each
associated with a clause $C_j$ and a sign
$s \in \{-1,+1\}$. At each test, the opponent
chooses between two publicly observable actions,
\emph{pass} and \emph{fail}. The opponent's fixed
strategy assigns probability
\[
k_j \rho_j^{(-1)^h s}
\]
to passing the test. Equivalently, the probabilities
of passing are given by
\[
\begin{array}{c|cc}
 & h=0 & h=1 \\ \hline
s=+1 & \rho_j^2/2 & 1/2 \\
s=-1 & 1/2 & \rho_j^2/2
\end{array}
\]
Since $1/2 < \rho_j < 1$, the probability of each
action lies in $[1/8,7/8]$ under either type.

We first describe the main branch of the game.
If the opponent fails any test, the game terminates
and the responding player receives a payoff of one.
If the opponent passes every test, the responding
player receives a payoff of zero.

We process the variables in quantifier order. For
each existentially quantified variable, the responding
player chooses its truth value. For each universally
quantified variable, the opponent chooses its truth
value uniformly at random, independently of its
private type and all previous actions. All choices
are publicly observable.

Immediately after assigning each variable, we
perform a test for each occurrence of that variable
in the formula, in a fixed order. The test associated
with an occurrence in clause $C_j$ has sign $+1$
if the corresponding literal is true and sign $-1$
otherwise. The two sequences of tests corresponding
to the two possible truth values of a variable merge
before the next variable is assigned.

Each test is represented by a distinct public state
that specifies both the associated clause and the
sign of the test. Thus, the opponent's strategy
depends only on the current public state and its
private type.

After all variables have been assigned, we perform
three additional tests for each clause $C_j$. The
responding player chooses the signs of the first
two tests sequentially, while the third test has
a fixed sign of $-1$.

Let $s_j$ denote the number of true literal
occurrences in clause $C_j$, and let
$z_j \in \{0,1,2\}$ denote the number of positive
signs chosen by the responding player for that
clause. The sum of the signs of the six tests
associated with clause $C_j$ is
\begin{align*}
e_j &= (2s_j-3)+(2z_j-2)-1 \\
    &= 2(s_j+z_j-3).
\end{align*}
If $C_j$ is satisfied, then $s_j \geq 1$, and
the responding player can choose $z_j=3-s_j$
to obtain $e_j=0$. Otherwise, $s_j=0$, and no
choice of $z_j$ yields $e_j=0$. Thus, the responding
player can simultaneously obtain $e_j=0$ for all
clauses if and only if the assignment satisfies
the formula's quantifier-free part.

Fix a deterministic contingent plan for the responding
player. For each sequence $y \in \{0,1\}^u$ of truth
values assigned to the universally quantified variables,
consider the history in which these assignments occur
and the opponent passes every test. This history has
positive probability under either opposing type.
Furthermore, since the responding player observes the
same history under both types, its choices are identical
under both types.

Let $e_j(y)$ denote the resulting sum of signs for
clause $C_j$, and define
\[
\kappa = \prod_{j=1}^{\ell} k_j^6,
\qquad
X_y = \prod_{j=1}^{\ell} \rho_j^{e_j(y)}.
\]
The probabilities of this history conditional on
$h=0$ and $h=1$ are $2^{-u}\kappa X_y$ and
$2^{-u}\kappa/X_y$, respectively. Thus, averaging
over the two opposing types, the probability that
the responding player receives a payoff of zero is
\[
\kappa 2^{-u}
\sum_{y \in \{0,1\}^u}
\frac{X_y+X_y^{-1}}{2}
\geq \kappa,
\]
where the inequality follows from the arithmetic
mean--geometric mean inequality. Equality holds
if and only if $X_y=1$ for every $y$.

Since the $p_j$ are distinct odd primes and each
$d_j$ is a power of two, the fundamental theorem
of arithmetic implies that $X_y=1$ if and only
if $e_j(y)=0$ for every $j$. Consequently, the
responding player can attain an expected payoff
of $1-\kappa$ in the main branch if and only if
it can ensure that every clause is satisfied for
every possible sequence of universally quantified
variable assignments.

If the quantified Boolean formula is true, the
responding player can follow a winning strategy
for the existentially quantified variables and
subsequently choose the additional signs so that
all exponents are zero. Conversely, if the formula
is false, any deterministic contingent plan induces
a strategy for the existentially quantified variables
by considering only histories in which every test
has been passed. There exists a sequence of assignments
to the universally quantified variables for which
this strategy leaves at least one clause unsatisfied.
Consequently, $X_y \neq 1$ for this sequence.

Since an optimal deterministic contingent plan exists,
the optimal expected payoff $V_{\mathrm{main}}$ in
the main branch satisfies
\[
V_{\mathrm{main}}
\begin{cases}
=1-\kappa & \text{if the formula is true},\\
<1-\kappa & \text{otherwise}.
\end{cases}
\]

Finally, we introduce an initial state at which the
opponent chooses between the main branch and an
auxiliary branch with equal probability, independently
of its type. The auxiliary branch consists of three
positive and three negative tests for each clause.
The responding player receives a payoff of one if
every test is passed and zero otherwise. The expected
payoff of this branch is therefore $\kappa$ under
either opposing type. Thus,
\[
V^*=\frac{1}{2}(V_{\mathrm{main}}+\kappa)
\begin{cases}
=1/2 & \text{if the formula is true},\\
<1/2 & \text{otherwise}.
\end{cases}
\]

The construction requires $O(n+\ell)$ public states.
Since the $\ell$th odd prime is $O(\ell\log(\ell+1))$,
the required primes can be generated in polynomial
time. Furthermore, the denominator of each test
probability is at most $2d_j^2<8p_j^2$, and the
quantity $\kappa$ need not be explicitly represented
in the game. All randomness is generated by the
opponent's fixed strategy, and the inactive player
at each state has a single available action.
Assigning the opponent the negative of the responding
player's payoff makes the game zero-sum. Thus, the
reduction can be performed in polynomial time.
\end{proof}

Theorem~\ref{thm:pspace} establishes PSPACE-completeness
of the exact best-response decision problem even when
there are only two opposing types. However, since the
difference between the optimal values in the two cases
can be exponentially small, the reduction does not
establish hardness of computing an approximate best
response with constant additive error.

\section{Experiments}
\label{sec:experiments}
We use the algorithm to evaluate fixed strategies in the four-player imperfect-information Hostility Game~\cite{Ganzfried20b:Parallel,Ganzfried21:Computing,Ganzfried22:Best}.
We measure the gains available to individual players, compare accuracy and runtime with earlier evaluators, and test the upper bounds against numerical and exact optima.

\subsection{Game and strategy profiles}

The Hostility Game consists of four players representing
one Blue vessel and three Red vessels. Each player
privately observes its own strength, drawn independently
and uniformly from $\{1,2\}$ at the start of the game.
Thus, each player faces eight possible opposing type
profiles. The Blue player has nine actions and each
Red player has seven.

The public state is a hostility level $h$, initially
zero. Each action increases hostility by a positive
amount. Let $d_h$ denote the sum of the hostility
increments corresponding to the four actions taken
at state $h$. If $h+d_h \geq K$, where $K$ is a
specified hostility threshold, the game terminates
and each player receives a payoff of $-200$.

Otherwise, let $\beta_j$ and $\rho_j$ denote the
base probabilities of success for the Blue player
and Red player $j$, respectively, determined by
their selected actions. Let $t_B$ and $t_j$ denote
their respective strengths. The probabilities of a
Blue victory, continuation, and a Red victory are
given by
\begin{equation}
\label{eq:game}
\begin{aligned}
P_B &= \prod_{j=1}^3 \beta_j^{t_j/t_B}, \\
P_C &= (1-P_B)\prod_{j=1}^3
(1-\rho_j^{t_B/t_j}), \\
P_R &= 1-P_B-P_C.
\end{aligned}
\end{equation}

A victory results in a payoff of $100$ for each
winning player and $-100$ for each losing player.
If the game continues, the players observe the
updated hostility level $h+d_h$ but do not observe
the individual actions taken by their opponents.
Thus, when updating beliefs, we must sum over all
opposing action profiles consistent with the observed
hostility level, as in Equation~\eqref{eq:averaging}.
Since every action increases hostility, the public
state graph is acyclic.

We evaluate strategy profiles generated by two
previously developed algorithms for computing
approximate Nash equilibria in this setting,
ST-PIFP and ST-PIFP-TDV~\cite{Ganzfried21:Computing}.
Sequential Topological PI-FP (ST-PIFP) adapts
PI-FP~\cite{Ganzfried09:Computing}, which combines
policy iteration and fictitious play, to games with
persistent private types by processing the game states
in topological order and updating type distributions
using Bayes' rule. ST-PIFP-TDV additionally computes
separate continuation values for each possible
type profile. For convenience, we refer to the
latter algorithm as TDV.

For each $K \in \{50,100,150,200,300\}$, we evaluate
the strategy profiles generated by 25 successive
iterations of each algorithm. Each prescribed strategy
depends only on the current hostility level and the
player's own type, while a best response can depend
on the entire history of the player's actions and
observations. Since each of the four players has two
possible types, we perform eight best-response
computations for each of the 250 strategy profiles,
for a total of 2,000 best-response computations.

For each strategy profile $\sigma$, let $B_{p,t}$
denote the expected payoff to player $p$ of type $t$
under $\sigma$, which we compute by backward induction.
Let $V^*_{p,t}$ denote the corresponding best-response
value against $\sigma_{-p}$. The maximum expected
payoff gain from deviating for player $p$ of type $t$
is therefore
\[
d_{p,t}=V^*_{p,t}-B_{p,t}.
\]
Since each player's two types are equally likely,
the degree of Nash equilibrium approximation is
\begin{equation}
\label{eq:epsilon}
\epsilon(\sigma)=
\max_{p \in N}\frac{1}{2}(d_{p,1}+d_{p,2}).
\end{equation}
We average over types before maximizing over players
because a player can condition its deviation on its
own private type.

Given bounds $[L_{p,t},U_{p,t}]$ on $V^*_{p,t}$ and
$[B^-_{p,t},B^+_{p,t}]$ on $B_{p,t}$, we obtain
\[
L_{p,t}-B^+_{p,t}
\leq d_{p,t} \leq
U_{p,t}-B^-_{p,t}.
\]
Substituting these lower and upper bounds into
Equation~\eqref{eq:epsilon} yields corresponding
bounds on $\epsilon(\sigma)$.

For the initial experiments, we use double-precision
arithmetic with a target interval width of
$\eta=2\times 10^{-4}$ and a maximum of 30,000
node expansions per best-response computation.
For $K=50$, we subsequently recompute all 400 best
responses using $\eta=10^{-9}$ and a maximum of
300,000 node expansions per response.
When constructing the initial collection of contingent
plans, we use each pure belief and the uniform belief
over opposing types. We also consider additional
candidate plans obtained by changing only the initial
action and by performing up to six iterations of
policy improvement using the distribution of types
reaching each public state. We evaluate each candidate
by backward induction and retain the highest lower
bound, including the payoff of the prescribed strategy.

For 17 of the 250 strategy profiles, we replace the
initial estimates with results obtained using a
separate verification procedure. These computations
allow up to 100,000 node expansions and additionally
consider uniform beliefs over each pair of opposing
types when constructing the initial collection of
contingent plans.

The verification procedure uses outward rounding
to compute lower bounds on the payoffs of feasible
plans, upper bounds on best-response values, and
intervals containing the prescribed strategy payoffs.
It also rechecks the pruning conditions using these
bounds. The resulting certificates account for
floating-point errors in evaluating the game with
the supplied double-precision coefficients, but
exclude errors incurred in constructing those
coefficients.

\subsection{Evaluating the degree of Nash equilibrium
approximation}
\label{sec:eval}

We first investigate the importance of computing a
full best response when evaluating the degree of
Nash equilibrium approximation. We compare the
maximum expected payoff gain from deviating only
at the initial state and subsequently following the
prescribed strategy (Opening) with the maximum
expected payoff gain from an unrestricted deviation
(Full). In both cases, the deviating player can
condition its actions on its private type.

Table~\ref{tab:profiles} presents the median maximum
expected payoff gain over the 25 strategy profiles
for each algorithm and hostility threshold. For the
full best response, we use the midpoint of the
computed interval for $\epsilon(\sigma)$.
In 153 of the 250 strategy profiles, the estimated
gain from a full best response exceeds that from
an opening deviation by more than one payoff unit.
The median difference across all 250 profiles is
1.3833. For every hostility threshold considered, TDV produces
a smaller median value of $\epsilon$ than ST-PIFP
under both evaluation methods.
\begin{table}[t]
\centering
\small
\begin{tabular*}{\linewidth}{@{\extracolsep{\fill}}lrrrr@{}}
\toprule
 & \multicolumn{2}{c}{ST-PIFP} & \multicolumn{2}{c}{TDV}\\
\cmidrule(lr){2-3}\cmidrule(l){4-5}
$K$ & Opening & Full & Opening & Full\\
\midrule
50  & 1.8366 & 4.1540 & 0.0084 & 0.0278\\
100 & 2.0879 & 3.6156 & 0.0810 & 0.3757\\
150 & 7.0652 & 9.9198 & 0.0162 & 0.5006\\
200 & 10.1047 & 16.1357 & 5.3753 & 8.5763\\
300 & 7.1083 & 12.9356 & 2.9118 & 6.7962\\
\bottomrule
\end{tabular*}
\caption{Median maximum unilateral gain over 25 profiles per column and game size. Opening changes only the first move. Full uses the midpoint of the interval for $\epsilon$ in~\eqref{eq:epsilon}.}
\label{tab:profiles}
\end{table}

For some strategy profiles, restricting deviations
to the initial state drastically underestimates the
degree of Nash equilibrium approximation. For example,
consider the strategy profile generated by the eighth
iteration of TDV for $K=300$. The maximum expected
payoff gain from an opening deviation is only
$0.006108$, while our algorithm certifies that
\[
7.52445 \leq \epsilon(\sigma) \leq 7.52447.
\]
In particular, player 3 can improve its expected
payoff by approximately $6.5710$ and $8.4779$ for
types 1 and 2, respectively.
Thus, the maximum expected payoff gain from an
unrestricted deviation is over three orders of
magnitude larger than that from an opening deviation.

The incentive to deviate can also vary substantially
across players and private types. For example, consider
the strategy profile generated by the tenth iteration
of TDV for $K=100$, which we also use for the runtime
comparison in Section~\ref{sec:runtime}. The maximum
expected payoff gains from deviating for the four
players, averaged over their respective private types,
are approximately $0.31794$, $7.67232$, $0.84034$,
and $0.63831$. Thus, $\epsilon(\sigma)\approx 7.67232$
is determined by player 2. However, even for this
player, the maximum expected payoff gain is $15.08122$
for type 1 and only $0.26343$ for type 2.

The computed response can prescribe different actions at
the same public state depending on the history of play.
For example, consider player 3 of type 2 at TDV iteration
22 for $K=150$. After taking action 5 twice, the player
can reach hostility level 96 through two different histories.
Following $0 \to 87 \to 96$, the posterior probability
that Blue is of type 2 is $0.08569\%$, and the computed
plan prescribes action 5. Following $0 \to 30 \to 96$,
this probability is $99.99670\%$, and the plan prescribes
action 1. A strategy conditioning only on the current
public state and the player's own type cannot implement
both decisions.

To evaluate the accuracy of our algorithm, we compute
best responses by exhaustive search for $K=50$,
enumerating all possible actions and observations.
The 50 strategy profiles yield 400 best-response problems,
one for each combination of player and private type
for each profile. Of the 50 saved strategy files,
42 have distinct contents. The median absolute difference
between the midpoint of our computed interval and the
best-response payoff obtained by exhaustive search is
$3.40\times 10^{-11}$, and the maximum absolute
difference is below $5\times 10^{-10}$.

We also compare the accuracy of our algorithm with that
of the earlier sequential algorithm~\cite{Ganzfried21:Computing}.
The archived implementation approximates the joint posterior
distribution by the product of its marginals, discards
observations below a likelihood threshold, and determines
when to terminate by comparing estimates at successive
search depths. Its estimates of $\epsilon$ exceed those
obtained by exhaustive search for all 50 profiles, with
a median absolute error of 1.2710. For example, at iteration
25 of ST-PIFP, the earlier algorithm reports
$\epsilon=1.299277$, whereas exhaustive search yields
$\epsilon=0.028293$. The maximum absolute error of our
estimates of $\epsilon$ is below $4.54\times 10^{-10}$.

As an additional verification, we independently evaluated
the plans returned by our algorithm for all eight
best-response problems at $K=100$ and TDV iteration 10,
using a target interval width of $10^{-10}$.
An independent implementation reconstructed the game
and evaluated each returned plan. The maximum absolute
difference between the payoffs computed by the two
implementations was below $3\times 10^{-12}$.

\subsection{Runtime comparisons}
\label{sec:runtime}

The parallel algorithm of~\cite{Ganzfried22:Best}
assigns a separate worker to each possible opening
action. That paper also proposed a nonconvex
mixed-integer quadratically constrained program (QCP)
for allocating processor cores to subtrees of
different sizes. However, this approach requires
estimates of subtree sizes and was not implemented.
We therefore compare against the parallel algorithm
evaluated experimentally in that paper, computing
a best response for Blue type 1 at $K=100$ after
ten iterations of TDV.

Since the original parallel executable was unavailable,
we reimplemented the algorithm in C++ using the archived
recursive procedure and its cutoff rule. We could not
verify that the archived strategy profile was identical
to the one used in the original experiments.
However, at likelihood cutoffs of $10^{-2}$ and $10^{-3}$,
the payoff estimates of our reimplementation agree
with those of the archived Java implementation to within
$1.5\times 10^{-12}$.

Both algorithms were implemented in C++17 and run on
the same Linux machine using the same preloaded tables.

\begin{table}[t]
\centering
\small
\begin{tabular*}{\linewidth}{@{\extracolsep{\fill}}lrrr@{}}
\toprule
Method & Seconds & Ratio & Payoff estimate\\
\midrule
Parallel BR $10^{-2}$ & 0.03992 & $1.68\times$ & $-102.0391$\\
Parallel BR $10^{-3}$ & 0.12661 & $5.33\times$ & $-102.0414$\\
Parallel BR $10^{-4}$ & 2.38364 & $100.31\times$ & $-102.0441$\\
Parallel BR $10^{-5}$ & $>12$ & $>500\times$ & ---\\
Parallel BR $0$       & $>12$ & $>500\times$ & ---\\
\midrule
Certified BR & \textbf{0.02376} & $1.00\times$ & $-104.2326$\\
\bottomrule
\end{tabular*}
\caption{Runtime comparison for Blue type 1 at $K=100$
and TDV iteration 10. Each Parallel BR row specifies the
likelihood cutoff used by the parallel algorithm.
Ratios are relative to the unrounded median runtime
of our algorithm. Timeouts yield lower bounds on
runtime ratios.}
\label{tab:fixed}
\end{table}

Table~\ref{tab:fixed} compares the runtimes and payoff
estimates of the two algorithms. The parallel algorithm
uses nine threads, while our algorithm uses a single
thread. We report median wall-clock times over 21 runs
of our algorithm and three runs of the parallel algorithm
for each cutoff at which it completed within the
12-second time limit.

Our algorithm takes 23.76 milliseconds, including
preprocessing, search, verification, and evaluation of
the returned plan. At a likelihood cutoff of $10^{-4}$,
the parallel algorithm takes 2.38 seconds, approximately
100 times as long. Even at the most aggressive cutoff
of $10^{-2}$, it takes 1.68 times as long. At cutoffs
of $10^{-5}$ and zero, it exceeds the time limit,
taking over 500 times as long as our algorithm.

The parallel algorithm considers at most 13 decisions
and approximates the joint posterior distribution by
the product of its marginals. Both approximations
remain even when the likelihood cutoff is zero.
In contrast, Certified BR maintains the joint posterior
distribution and considers the entire game with a
payoff tolerance of $10^{-10}$. For $K=100$, the
maximum number of decisions is 15, since each stage
increases hostility by at least seven and the sequence
of hostility levels $0,7,14,\ldots,98$ is feasible.
Thus, the runtime comparison does not control for
solution accuracy, as the parallel algorithm provides
no corresponding error guarantee.

To examine the effects of these two approximations,
we modify the parallel algorithm while holding the
likelihood cutoff fixed at $10^{-4}$. Increasing the
maximum number of decisions from 13 to 15 changes the
estimated payoff from $-102.0441$ to $-104.2281$.
Additionally maintaining the joint posterior distribution
changes the estimate by only $0.000208$. Thus, increasing the search horizon alone eliminates
approximately 99.8\% of the absolute difference
between the payoff estimates of Parallel BR and
Certified BR on this instance.

However, approximating the joint posterior distribution
by the product of its marginals can introduce substantial
error in other instances. For example, for player 2 of
type 1 at $K=50$ and ST-PIFP iteration 21, exhaustive
search with no likelihood cutoff yields a payoff of
$-44.0210$ using the product approximation and
$-46.4463$ using the joint posterior distribution.

On the $K=100$ instance in Table~\ref{tab:fixed},
Certified BR expands 260 nodes and selects opening
action 3, while Parallel BR makes over 60 million
recursive calls at a likelihood cutoff of $10^{-4}$.
These counts are not directly comparable, since each
node expansion of Certified BR evaluates all remaining
actions and their children.

Interestingly, the initial plan library already contains
a plan whose payoff is within $4\times 10^{-8}$ of
optimality. However, the initial upper bound is too
loose to establish this. The final payoff interval
has width $7.98\times 10^{-11}$. Of the median total
runtime of 23.76 milliseconds, verification and evaluation
of the returned plan account for a median of
18.59 milliseconds. We also compare Certified BR with the earlier sequential
algorithm~\cite{Ganzfried21:Computing} on the problem
of computing best responses for all eight player-type
combinations. Both algorithms run in a single thread
using the same preloaded tables. Our C++ reimplementation
of the sequential algorithm uses a likelihood cutoff of
$0.01$ and increases the search depth until the expected
payoffs of all four players change by at most $0.01$
between successive depths or the depth parameter reaches
24. At common completed depths, its payoff estimates
agree with those of the original Java implementation
to within $6\times 10^{-12}$.

Certified BR uses a target interval width of $10^{-9}$
for $K=50$ and $9\times 10^{-6}$ for $K=150$ and
$K=300$. Its runtime includes preprocessing, search,
verification, and evaluation of the returned plans.

\begin{table}[t]
\centering
\small
\begin{tabular*}{\linewidth}{@{\extracolsep{\fill}}lrrrr@{}}
\toprule
Algorithm & $K$ & Iteration & Sequential BR & Certified BR\\
\midrule
ST-PIFP & 50 & 25 & 0.0033 & 0.0658\\
 & 150 & 10 & $>12$ & 3.90\\
 & 300 & 25 & $>12$ & 11.06\\
\midrule
TDV & 50 & 25 & 0.0126 & 0.0842\\
 & 150 & 10 & $>12$ & 3.00\\
 & 300 & 25 & $>12$ & 4.79\\
\bottomrule
\end{tabular*}
\caption{Single-threaded CPU time in seconds for computing
all eight best responses. Each entry represents one run,
with a time limit of 12 seconds.}
\label{tab:cpu}
\end{table}

As shown in Table~\ref{tab:cpu}, the sequential algorithm
is faster on both instances with $K=50$. However, it
exceeds the time limit on all four instances with
$K=150$ and $K=300$, for which Certified BR takes
between 3.00 and 11.06 seconds.

\subsection{Tightness of the upper bounds}
\label{sec:boundtest}

The runtime experiments use the QMDP upper bound
at the search frontier. We now evaluate the tightness
of the stronger upper bounds developed in Section~3
at the root prior to performing any search.
Theorem~\ref{thm:order} establishes that
\[
 V\le\Up[J_*]\le\Up[J_0]\le
 \min\{\Up[P],\Up[G]\}\le\UQ.
\]
We compute these bounds using ordinary floating-point
arithmetic. While tighter upper bounds can reduce
the amount of search required, their effect on overall
runtime also depends on their computational cost.

We first consider the instance used for the runtime
comparison in Table~\ref{tab:fixed}. The expected payoff
of Blue type 1 is approximately $-104.60745804$ under
the prescribed strategy and $-104.23264048$ under a
best response. The certified payoff intervals imply
that the optimal deviation gain lies in
\[
 [0.37481755319,\;0.37481755328].
\]
Subtracting the prescribed payoff from each upper
bound preserves their ordering and yields upper bounds
on the optimal deviation gain.

Table~\ref{tab:theorycheck} shows that $\Up[J_0]$
provides only a marginal improvement over $\Up[P]$
on this instance. However, the recursive bound
$\Up[J_*]$ eliminates an additional $25.4\%$ of the
remaining gap and $98.02\%$ of the original gap
between the QMDP upper bound and the optimal
deviation gain.

\begin{table}[t]
\centering
\small
\begin{tabular*}{\linewidth}{@{\extracolsep{\fill}}lrr@{}}
\toprule
Bound & Gain estimate & Excess\\
\midrule
QMDP & 0.49649545 & 0.12167790\\
FIB / TIB $\Up[G]$ & 0.38265820 & 0.00784065\\
Pair LP $\Up[P]$ & 0.37804267 & 0.00322512\\
Common action $\Up[J_0]$ & 0.37804263 & 0.00322508\\
Recursive $\Up[J_*]$ & 0.37722430 & \textbf{0.00240675}\\
\midrule
Checked midpoint & 0.37481755 & ---\\
\bottomrule
\end{tabular*}
\caption{Upper estimates of the gain for Blue type 1 in Table~\ref{tab:fixed}. Excess is measured from the midpoint of the checked gain interval before rounding.}
\label{tab:theorycheck}
\end{table}

We next compare the upper bounds with the optimal
best-response payoffs obtained by exhaustive search
for $K=50$. Of the 400 best-response problems,
$\Up[J_*]$ is within $10^{-4}$ of the optimal payoff
in 335 cases (83.75\%), compared with 154 cases
(38.5\%) for QMDP. The maximum gap decreases from
6.197 to 0.668. Thus, although the recursive bound
is substantially tighter, some instances still require
additional search to establish near-optimality.
Due to floating-point rounding, some upper estimates
fall below the enumerated optimum by less than
$1.2\times 10^{-13}$.

\begin{table}[t]
\centering
\small
\begin{tabular*}{\linewidth}{@{\extracolsep{\fill}}lrrr@{}}
\toprule
Upper bound & Median gap & $\le 0.01$ & $\le 0.1$\\
\midrule
QMDP & 0.72055 & 363 & 534\\
FIB / TIB $\Up[G]$ & 0.16566 & 656 & 900\\
Pair LP $\Up[P]$ & 0.04101 & 782 & 1,169\\
Common action $\Up[J_0]$ & 0.00880 & 1,011 & 1,413\\
Recursive $\Up[J_*]$ & \textbf{0.00207} & \textbf{1,161} & \textbf{1,543}\\
\bottomrule
\end{tabular*}
\caption{Initial upper estimate minus the lower endpoint from detailed search. The last two columns count responses meeting each threshold out of 2,000.}
\label{tab:tight}
\end{table}

For all 2,000 best-response problems, we measure the
gap between each initial upper bound and the lower
bound obtained by Certified BR. In exact arithmetic, the initial upper bound
overestimates the optimal value by at most this gap.
The ordering established
by Theorem~\ref{thm:order} holds to within
$2\times 10^{-13}$, with the lower bound replacing $V$.

As shown in Table~\ref{tab:tight}, the median gap
decreases from 0.72055 for QMDP to 0.00207 for
$\Up[J_*]$, a reduction by a factor of approximately
348. The recursive bound achieves a gap of at most
0.01 on 1,161 problems, compared with 363 for QMDP.
Even for the largest games ($K=300$), the recursive
bound achieves this threshold on 142 of the 400
problems, compared with only 11 for QMDP.

We also evaluate the tightness of the resulting bounds
on the degree of Nash equilibrium approximation
$\epsilon$ for each of the 250 strategy profiles.
Applying Equation~\eqref{eq:epsilon} to the eight
best-response estimates, let $\epsilon_{\rm Q}$ and
$\epsilon_J$ denote the upper estimates obtained using
QMDP and $\Up[J]$, respectively, and let $\epsilon_L$
denote the common lower estimate obtained by Certified BR.
We measure the fraction of the initial gap closed by
$\Up[J]$ as
\[
\frac{\epsilon_{\rm Q}-\epsilon_J}
     {\epsilon_{\rm Q}-\epsilon_L}.
\]
The denominator exceeds $10^{-6}$ for all 250 profiles.
The median fraction of the gap closed is 44.5\% for
$G$, 84.1\% for $P$, 89.9\% for $J_0$, and 93.9\%
for $J_*$. The recursive bound improves upon
$\Up[J_0]$ by more than $10^{-8}$ payoff units
on 248 of the 250 profiles.

\subsection{Experiments on randomly generated games}

To evaluate our theoretical results more generally,
we generated 360 small instances for which we could
compute exact best-response values by exhaustive search
and evaluate our bounds using rational arithmetic.

Each instance begins with a forced action that yields
no information about the opposing type. Instance
$j\in\{0,\ldots,359\}$ has $2+(j\bmod 5)$ possible
opposing types and $1+(j\bmod 4)$ subsequent decisions.
Each public state specifies the current time step and
the most recent binary signal. The responding player
has two available actions at each subsequent decision.

At each nonfinal state following the forced initial
action, for each action and opposing type, the
probabilities of the two possible continuation
signals are drawn independently and uniformly
from $\{0,1/8,2/8,3/8\}$.
The remaining probability is
assigned to termination. The final decision always
results in termination.

Payoffs are received only upon termination and are
drawn uniformly from $\{0,1/9990,\ldots,1\}$.
For instances in which $j$ is divisible by three,
we instead draw payoffs uniformly from $\{0,1\}$
to increase the frequency of ties. For instances in
which $j$ is divisible by seven, transition probabilities
and payoffs are identical across opposing types.
The prior distribution is obtained by independently
drawing an integer uniformly from $\{1,\ldots,9\}$
for each type and normalizing the resulting weights.

We use Python's random number generator with seed
130546 and solve the linear programs using a simplex
implementation with exact rational arithmetic.

Since the initial action $a$ is forced, the gap
$U_a-V_a$ is precisely the value of revealing the
opposing type after the initial action. We say that
a bound $\Up[J]$ detects a positive gap if
$\Up[J]<U_a$. For instances with a positive gap,
the fraction of the gap closed by $\Up[J]$ is
\[
\frac{U_a-\Up[J]}{U_a-V_a}.
\]

Of the 360 instances, 273 have a positive gap.
The pairwise LP bound $\Up[P]$ detects 272 of these
gaps, while $\Up[J_*]$ detects all 273.
In the one instance where the pairwise LP bound
fails to detect a positive gap, all three pairs
of opposing types are compatible, but the set of
all three types is incompatible. Both $\Up[J_0]$
and $\Up[J_*]$ recover the exact best-response
value of $77/128$, whereas the QMDP upper bound
is $83/128$. In 246 instances, each type has a unique optimal
action at every reachable decision given knowledge
of the type. Consistent with Theorem~\ref{thm:pair},
the pairwise LP bound detects every positive gap
among these instances.

The median fractions of the gap closed by
$\Up[P]$, $\Up[J_0]$, and $\Up[J_*]$ are 83.12\%,
96.29\%, and 98.23\%, respectively. These bounds
recover the exact best-response value in 66, 103,
and 113 of the 273 instances, respectively.

We also evaluate the tightness of the bounds on
the value of information established in
Theorem~\ref{thm:omega}. We set $R=1$ and use a
conservative estimate of $\Delta$ obtained by
minimizing the opportunity cost over all states
and types, including unreachable ones.

For each of the 273 instances with a positive gap,
we divide the lower and upper bounds by the exact
value of $U_a-V_a$. The median ratios are 0.0264
and 7.60, respectively. The lower bound is zero
in 78 instances.

\section{Conclusion}
We presented Certified BR, an algorithm for computing
best responses in multiplayer imperfect-information
stochastic games with persistent private types and
acyclic state transitions. The algorithm returns a
feasible contingent plan together with an upper bound
on its suboptimality. Certified BR and our recursive 
upper bound extend to general finite-horizon POMDPs, 
even when the state
graph contains cycles and the hidden state evolves
stochastically.

In experiments on the Hostility Game, allowing
deviations beyond the initial action increased the
estimated degree of Nash equilibrium approximation
by more than one payoff unit for 153 of 250 strategy
profiles. On the benchmark from prior work, our
single-threaded algorithm was approximately 100 times
faster than our nine-threaded reimplementation of the parallel algorithm
with a likelihood cutoff of $10^{-4}$.

We also derived a hierarchy of upper bounds that
exploit conflicts between optimal actions for different
opposing types. We proved that pairwise comparisons
suffice to detect every strict overestimate of the
QMDP bound under a uniqueness assumption and
characterized the effect of ties. Our strongest
recursive bound reduced the median initial gap from
0.72055 to 0.00207 across 2,000 best-response problems.

\section*{Use of AI}
We used ChatGPT and Codex (both from OpenAI) to
assist with algorithm development, theoretical analysis,
proofs, implementation, experimentation, and analysis
of results. These tools also assisted with verification
of theoretical and empirical results, including comparisons
against exhaustive search, independent evaluation of
computed strategies, and calculations using exact
arithmetic. We additionally used these tools to improve
the clarity, conciseness, and formatting of the manuscript.

% Keep the bibliography on one page.
\begingroup
\small
\apptocmd{\thebibliography}{\setlength{\itemsep}{2pt}}{}{}
\bibliographystyle{plain}
\bibliography{C://FromBackup/Research/refs/dairefs}

\begin{thebibliography}{10}

\bibitem{Brown51:Iterative}
George~W. Brown.
\newblock Iterative solution of games by fictitious play.
\newblock In {\em Activity Analysis of Production and Allocation}. John Wiley
  \& Sons, 1951.

\bibitem{Chen06:Settling}
Xi~Chen and Xiaotie Deng.
\newblock Settling the complexity of 2-player {N}ash equilibrium.
\newblock In {\em {Proceedings of the IEEE Annual Symposium on Foundations of
  Computer Science (FOCS)}}, 2006.

\bibitem{Fijalkow26:Approximating}
Nathana{\"e}l Fijalkow, Arka Ghosh, Roman Kniazev, Guillermo~A. P{\'e}rez, and
  Pierre Vandenhove.
\newblock Approximating the reachability value of posterior-deterministic
  {POMDPs}.
\newblock arXiv:2602.07473, 2026.

\bibitem{Ganzfried21:Computing}
Sam Ganzfried.
\newblock Computing {N}ash equilibria in multiplayer {D}{A}{G}-structured
  stochastic games with persistent imperfect information.
\newblock In {\em Proceedings of the {C}onference on {D}ecision and {G}ame
  {T}heory for {S}ecurity ({G}ame{S}ec)}, 2021.

\bibitem{Ganzfried22:Best}
Sam Ganzfried.
\newblock Best response computation in multiplayer imperfect-information
  stochastic games.
\newblock In {\em Proceedings of the {F}lorida {A}rtificial {I}ntelligence
  {R}esearch {S}ociety {C}onference (FLAIRS)}, 2022.

\bibitem{Ganzfried20b:Parallel}
Sam Ganzfried, Conner Laughlin, and Charles Morefield.
\newblock Parallel algorithm for {N}ash equilibrium in multiplayer stochastic
  games with application to naval strategic planning.
\newblock In {\em Proceedings of the International Conference on Distributed
  Artificial Intelligence (DAI)}, 2020.

\bibitem{Ganzfried09:Computing}
Sam Ganzfried and Tuomas Sandholm.
\newblock Computing equilibria in multiplayer stochastic games of imperfect
  information.
\newblock In {\em Proceedings of the 21st International Joint Conference on
  Artificial Intelligence (IJCAI)}, 2009.

\bibitem{Hadzilacos25:Restricted}
Vassos Hadzilacos.
\newblock Restricted forms of {TQBF} that are {PSPACE}-complete.
\newblock Computer Science C63, University of Toronto, 2025.

\bibitem{Hauskrecht00:Value}
Milo{\v s} Hauskrecht.
\newblock Value-function approximations for partially observable {Markov}
  decision processes.
\newblock {\em Journal of Artificial Intelligence Research}, 13:33--94, 2000.

\bibitem{Krale25:Tighter}
Merlijn Krale, Wietze Koops, Sebastian Junges, Thiago~D. Sim{\~a}o, and Nils
  Jansen.
\newblock Tighter value-function approximations for {POMDPs}.
\newblock In {\em Proceedings of the 24th International Conference on
  Autonomous Agents and Multiagent Systems (AAMAS)}, pages 1200--1208, 2025.

\bibitem{Kurniawati08:SARSOP}
Hanna Kurniawati, David Hsu, and Wee~Sun Lee.
\newblock {SARSOP}: {Efficient} point-based {POMDP} planning by approximating
  optimally reachable belief spaces.
\newblock In {\em Proceedings of Robotics: Science and Systems}, 2008.

\bibitem{Littman95:Learning}
Michael~L. Littman, Anthony~R. Cassandra, and Leslie~P. Kaelbling.
\newblock Learning policies for partially observable environments: {Scaling}
  up.
\newblock In {\em Proceedings of the 12th International Conference on Machine
  Learning (ICML)}, pages 362--370, 1995.

\bibitem{Ong09:POMDPs}
S.~C.~W. Ong, S.~W. Png, D.~Hsu, and W.~S. Lee.
\newblock {POMDPs} for robotic tasks with mixed observability.
\newblock In {\em Proceedings of Robotics: Science and Systems}, 2009.

\bibitem{Papadimitriou87:Complexity}
Christos~H. Papadimitriou and John~N. Tsitsiklis.
\newblock The complexity of {M}arkov decision processes.
\newblock {\em Mathematics of Operations Research}, 12(3):441--450, 1987.

\bibitem{Pineau03:Point}
Joelle Pineau, Geoffrey~J. Gordon, and Sebastian Thrun.
\newblock Point-based value iteration: {An} anytime algorithm for {POMDPs}.
\newblock In {\em Proceedings of the 18th International Joint Conference on
  Artificial Intelligence (IJCAI)}, pages 1025--1031, 2003.

\bibitem{Raskin14:Multiple}
Jean-Fran{\c{c}}ois Raskin and Ocan Sankur.
\newblock Multiple-environment {Markov} decision processes.
\newblock In {\em 34th International Conference on Foundation of Software
  Technology and Theoretical Computer Science (FSTTCS)}, volume~29 of {\em
  Leibniz International Proceedings in Informatics}, pages 531--543, 2014.

\bibitem{Ross08:Online}
St{\'e}phane Ross, Joelle Pineau, S{\'e}bastien Paquet, and Brahim Chaib-draa.
\newblock Online planning algorithms for {POMDPs}.
\newblock {\em Journal of Artificial Intelligence Research}, 32:663--704, 2008.

\bibitem{Smallwood73:Optimal}
Richard~D. Smallwood and Edward~J. Sondik.
\newblock The optimal control of partially observable {Markov} processes over a
  finite horizon.
\newblock {\em Operations Research}, 21(5):1071--1088, 1973.

\bibitem{Smith04:Heuristic}
Trey Smith and Reid Simmons.
\newblock Heuristic search value iteration for {POMDPs}.
\newblock In {\em Proceedings of the 20th Conference on Uncertainty in
  Artificial Intelligence (UAI)}, pages 520--527, 2004.

\end{thebibliography}
\endgroup

\end{document}